\documentclass[prl,aps,english,twocolumn,notitlepage,superscriptaddress]{revtex4-2}

\usepackage{graphicx}
\usepackage{dcolumn}
\usepackage{rotating}
\usepackage{lipsum}
\usepackage{xcolor}
\usepackage{bm}
\usepackage[T1]{fontenc}  
\usepackage{multirow,amsmath,amssymb}
 \usepackage{babel} 
 \usepackage{txfonts}
 \usepackage{epsfig,epsf,psfrag} 
\usepackage{graphicx} 
\usepackage{pslatex}
\usepackage{epic,eepic} 
\usepackage{color,pstcol}
\usepackage{pstricks} 
\usepackage{fancyhdr} 
\usepackage{tabularx}
\usepackage{physics}
\usepackage{url}
\usepackage{listings}
\usepackage{color} 
\usepackage{caption}
\usepackage{ulem}
\usepackage{balance}
\usepackage{subcaption}
\usepackage{float}
\usepackage[utf8]{inputenc}
\usepackage{comment}

\usepackage{hyperref}
\hypersetup{
 colorlinks=true,
 linkcolor=blue,
 anchorcolor = blue,
 citecolor = blue,
 filecolor = blue,
 urlcolor = blue
}
\usepackage{dsfont}

\graphicspath{{Images/}}

\def \be {\begin{equation}} 
\def \ee {\end{equation}}

\begin{document}

\preprint{APS/123-QED}

\title{$\Delta_T$ noise reveals sign change in non-local correlations when shot noise does not}

\title{$\Delta_T$ noise reveals sign change in non-local correlations when shot noise does not}
\author{Sachiraj Mishra}%
\email{sachiraj29mishra@gmail.com}

\author{Colin Benjamin}%
\email{colin.nano@gmail.com}
\affiliation{School of Physical Sciences, National Institute of Science Education and Research, HBNI, Jatni-752050, India}
\affiliation{Homi Bhabha National Institute, Training School Complex, AnushaktiNagar, Mumbai, 400094, India }
\begin{abstract}
How much information about nonequilibrium quantum correlations can be accessed through charge-current noise? Although quantum shot noise probes correlations in mesoscopic conductors, its sign may not reveal qualitative changes induced by inelastic relaxation. We investigate zero-frequency charge-current cross-correlations in four-terminal quantum Hall (QH) and quantum spin Hall (QSH) systems coupled to probes that induce tunable inelastic scattering. We consider voltage probes (VP), which impose zero net charge current, and voltage-temperature probes (VTP), which additionally impose zero net heat current. In the energy-independent-scattering and linear-response regime, we derive an exact analytical relation between shot-noise and $\Delta_T$-noise cross-correlations. Although both observables arise from the same probe-induced reservoir-pair correlations, their distinct weights produce different signatures of inelastic relaxation. Additional probe-mediated contributions can drive $\Delta_T$-noise cross-correlations through a sign reversal even when the corresponding shot-noise correlation remains sign-definite. In particular, the VP shot-noise cross-correlation remains negative as transport evolves from coherent to increasingly inelastic, whereas the nonlocal $\Delta_T$-noise correlation reverses sign for both VP and VTP configurations. Thus, conventional shot-noise signs can miss qualitative changes in nonequilibrium current correlations that are revealed by $\Delta_T$ noise. Our results establish $\Delta_T$ noise as a sensitive complement to charge shot noise for probing inelastic relaxation and nonequilibrium quantum correlations.
\end{abstract}
\maketitle

\textit{Introduction---}Quantum Hall (QH) and quantum spin Hall (QSH) systems provide two paradigmatic platforms for investigating the interplay between topology and quantum transport. While QH systems host chiral edge modes arising from broken time-reversal symmetry in a strong magnetic field~\cite{PhysRevLett.45.494}, QSH systems support counterpropagating helical edge modes protected by time-reversal symmetry and originating from strong spin-orbit coupling~\cite{doi:10.1126/science.1133734, konig2007quantum, roth2009nonlocal}. Although these distinct edge-state mechanisms give rise to characteristic transport properties, conductance measurements alone may not always provide an unambiguous distinction between topological and trivial transport channels. This has motivated considerable interest in current fluctuations as complementary probes of mesoscopic transport \cite{PhysRevB.108.115301, mishra2026delta, Mishra_2026, mani2017probing}, since quantum noise provides access to carrier partitioning and correlations that are not directly captured by average currents. In particular, the cross correlation between currents measured at different terminals is sensitive to the underlying scattering processes and the nature of the conducting channels. Two complementary nonequilibrium noise responses are of particular interest: voltage-driven quantum shot noise and temperature-driven \(\Delta_T\) noise. Shot noise originates from the partitioning of charge carriers under an applied voltage bias and provides information about the transmission properties of a conductor. In contrast, \(\Delta_T\) noise is generated by a temperature bias and can persist even when the average charge current vanishes, thereby offering access to nonequilibrium correlations driven purely by thermal transport. Recent theoretical and experimental studies have established temperature-driven noise as a valuable probe of mesoscopic quantum transport and have explored its manifestations in different electronic systems~\cite{lumbroso2018electronic, shein2022electronic, PhysRevLett.127.136801, PhysRevLett.125.086801, PhysRevB.105.195423, PhysRevB.107.075409, PhysRevB.107.245301, PhysRevLett.125.106801, melcer2022absent, popoff2022scattering, sivre2019electronic, PhysRevResearch.7.023321,mishra2025delta, k95y-7zrb, mishra2026negative, shein2024delta, mishra2026delta, Mishra_2026, gtjm-rsqk, mishra2026temperature}. An important question, however, is how these two distinct noise responses evolve in topological conductors when inelastic scattering is present. Although topological edge states are protected against elastic backscattering under the appropriate symmetry conditions, inelastic processes can redistribute energy among carriers and substantially modify their nonequilibrium correlations. Understanding this interplay is essential for establishing the robustness and diagnostic potential of noise-based signatures of topological transport.

\begin{figure*}
\centering
\includegraphics[width=1.00\linewidth]{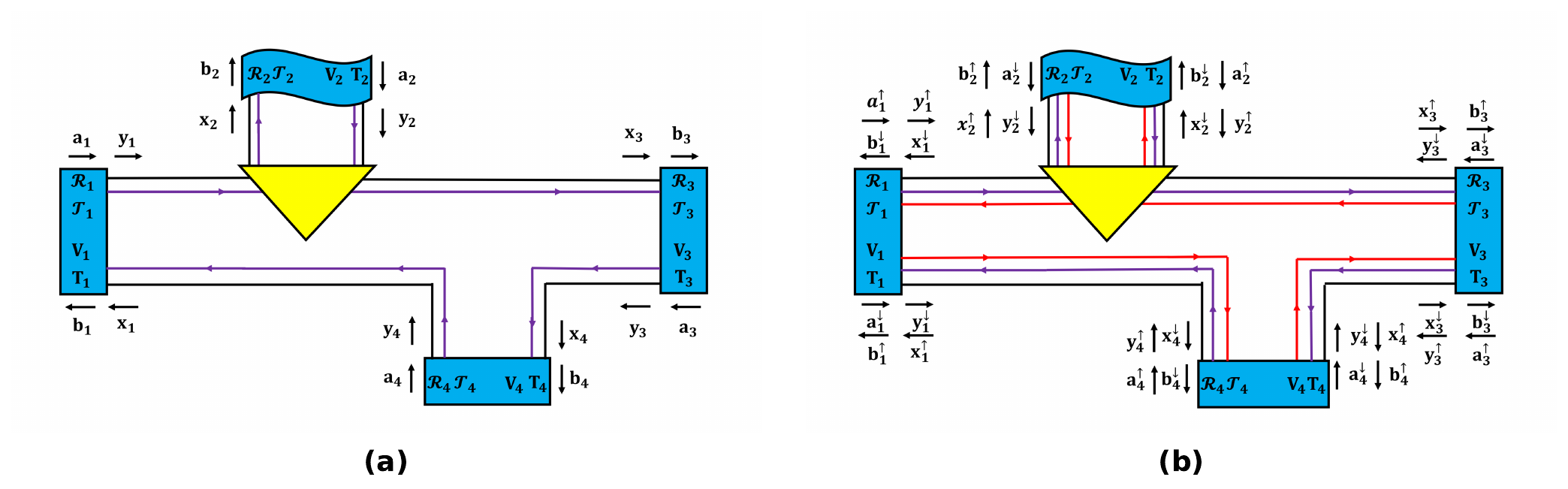}
\caption{Schematic representations of the (a) QH and (b) QSH transport configurations.}
\label{fig:1}
\end{figure*}

Here, we investigate the influence of inelastic scattering on the cross correlations of zero-temperature (ZT) quantum shot noise and temperature-driven \(\Delta_T\) noise in four-terminal QH and QSH systems. We incorporate inelastic processes through a fictitious Büttiker probe, whose coupling strength is controlled by a continuously tunable parameter \(\epsilon\). We consider two distinct probe configurations: the voltage probe (VP), which imposes a vanishing net charge current through the probe, and the voltage-temperature probe (VTP), which additionally requires the net heat current to vanish. These configurations allow us to examine how different constraints on charge and energy exchange influence the evolution of nonequilibrium noise correlations. Furthermore, we establish an exact analytical relation between shot-noise and $\Delta_T$-noise cross correlations within the energy-independent-scattering and linear-response regime. This relation establishes a direct connection between the two observables through their common probe-induced reservoir-pair correlations, while revealing how their distinct contributions lead to fundamentally different signatures of inelastic relaxation. It provides a direct analytical explanation of how $\Delta_T$ noise can undergo a sign reversal as inelastic scattering increases, even when the corresponding shot-noise cross correlation remains negative. We therefore investigate not only the contrasting behavior of these two noise observables but also the underlying correlation contributions responsible for this striking difference. Previous investigations have addressed the effects of inelastic scattering on shot-noise correlations in QH and QSH systems~\cite{PhysRevB.62.7454, mani2017probing}; here, we extend this perspective by providing a unified comparison of voltage-driven shot noise and temperature-driven \(\Delta_T\) noise, and by examining the latter within both VP and VTP configurations. We find that the two noise responses exhibit fundamentally different sensitivities to probe-induced inelastic scattering. The ZT shot-noise cross correlations remain negative in both QH and QSH systems, whereas their temperature-driven counterparts undergo a sign reversal with increasing inelastic scattering for both VP and VTP configurations. Moreover, the quantitative evolution of \(\Delta_T\) noise depends on the probe configuration, reflecting the additional self-consistent temperature constraint imposed in the VTP case. This contrasting behaviour demonstrates that the persistence of negative shot-noise cross correlations can mask qualitative changes in the underlying nonequilibrium correlations. In contrast, temperature-driven noise directly reveals these changes through a sign reversal, establishing its ability to uncover correlation dynamics that remain inaccessible to conventional shot-noise measurements. These findings demonstrate that $\Delta_T$ noise is particularly responsive to probe-induced inelastic relaxation in topological mesoscopic conductors, demonstrating its ability to reveal qualitative changes in nonequilibrium correlations in both chiral and helical edge-state systems.

The remainder of this Letter is structured as follows. We begin by introducing quantum noise, then ZT shot noise, and finally temperature-driven $\Delta_T$ noise, followed by the scattering description of the QH and QSH setups. We then incorporate probes describing inelastic scattering, considering both voltage-probe and voltage-temperature-probe configurations. We present the resulting noise correlations and their evolution with the strength of inelastic relaxation, followed by an analysis of their physical origin and implications for correlation-sensitive measurements. We conclude by summarizing the main results and discussing their prospects for experimental realization. All the technical derivations are presented in the Supplemental Material (SM). The Mathematica code used to perform calculations is in Github \cite{github}.

\textit{Theory---} We consider four-terminal QH and QSH systems in which inelastic scattering is introduced through a scatterer (yellow triangle), as shown in Fig.~\ref{fig:1}. The probe is considered as either a VP or a VTP. The main observables we use are the zero-frequency charge-current cross correlation between terminals 3 and 4 and its temperature-driven counterpart due to inelastic scattering. We denote the former by $S_{34}$ and the latter by $\Delta_T^{34}$. Both are obtained from the general quantum noise correlation between arbitrary terminals $i$ and $j$, $\{i,j \} \in \{1,2,3,4 \}$, which are calculated for general voltage and temperature biases, and the appropriate limiting procedure is then used to isolate either the ZT shot-noise contribution or the temperature-driven $\Delta_T$ contribution. In this letter, the chemical potential of terminal $\ell$ is written as $eV_\ell$, temperature is denoted as $T_\ell$, with the reservoir occupation described by the Fermi–Dirac function,
\begin{equation}
f_\ell(E)=
\frac{1}{\exp[(E-eV_\ell)/(k_B T_\ell)]+1}.
\end{equation}

We begin by determining the quantum shot-noise cross correlations for the coherent system, before introducing inelastic scattering, which provides the reference point for analyzing the effect of inelastic probes. The corresponding expressions can be obtained directly from the scattering matrix of the coherent QH and QSH systems and have been previously considered in Refs.~\cite{PhysRevB.62.7454,mani2017probing}. We therefore first derive the quantum shot-noise cross correlations ($S_{ij}^0$) for the coherent systems, before incorporating the additional scattering processes associated with the inelastic probes. This separation allows us to unambiguously identify the changes in the noise correlations that arise specifically from the presence of VP or VTP. Via a similar procedure, $\Delta_T$ noise due to inelastic scattering is obtained in the same scattering framework by applying a temperature difference across the reservoirs while enforcing the corresponding zero-current constraint.

\begin{table*}
\caption{Voltage and temperature bias arrangements employed for evaluating the shot-noise cross correlation $S_{34}$ and temperature bias induced $\Delta_T$-noise cross correlations $\Delta_T^{34}$. Terminal $2$ acts as the inelastic probe for both VP and VTP, and in case of QH as well as QSH systems.}
\label{tab:noise_configurations}
\begin{ruledtabular}
\begin{tabular}{lcccc}
\textbf{Noise}
&
\textbf{Probe type}
&
\textbf{Voltage configuration}
&
\textbf{Temperature configuration}
&
\textbf{Probe condition}
\\
\hline
$S_{34}$
&
VP
&
$V_1=V,\; V_3=V_4=0$
&
$T_1=T_2=T_3=T_4=0$
&
$\langle I_2\rangle=0$
\\[4pt]

$\Delta_T^{34}$
&
VP
&
$V_1=V_2=V_3=V_4=0$
&
$T_1=T+\dfrac{\Delta T}{2},\;
T_2=T_3=T_4=T-\dfrac{\Delta T}{2}$
&
$\langle I_2\rangle=0$
\\[4pt]

$\Delta_T^{34}$
&
VTP
&
$V_1=V_2=V_3=V_4=0$
&
$T_1=T+\dfrac{\Delta T}{2},\;
T_3=T_4=T-\dfrac{\Delta T}{2},\;
T_2=T+\delta T_2$
&
$\langle I_2\rangle=\langle J_2\rangle=0$
\end{tabular}
\end{ruledtabular}
\end{table*}

For the QH system, the zero-frequency current-noise correlation between terminals $i$ and $j$ can be written in the Landauer-Büttiker scattering formalism as,
\begin{equation}
\label{eq:1}
\begin{split}
Q_{ij}
={}&
G_0\sum_{\gamma,\delta}\int dE\,
\mathcal{A}_{\gamma\delta}^{(i)}(E)
\mathcal{A}_{\delta\gamma}^{(j)}(E)
\\
&\times
\left[
f_\gamma(E)\bigl(1-f_\delta(E)\bigr)
+
\bigl(1-f_\gamma(E)\bigr)f_\delta(E)
\right],
\end{split}
\end{equation}
where
$
\mathcal{A}_{\gamma\delta}^{(i)}
=\delta_{i\gamma}\delta_{i\delta}
-\mathcal{M}_{i\gamma}^{\dagger}\mathcal{M}_{i\delta}$ and $G_0 = \frac{2e^2}{h}$. Here, $\mathcal{M}_{i\gamma}$ denotes the scattering amplitude from an incoming state in terminal $\gamma$ to an outgoing state in terminal $i$, and $G_0$ denotes the appropriate conductance prefactor. The quantity $Q_{ij}$ describes the correlation between the current fluctuations $
\Delta I_i(t)
= \hat I_i(t)-\langle I_i\rangle,
\Delta I_j(t)
=\hat I_j(t)-\langle I_j\rangle.$ The mean current flowing through terminal \(i\) is given by,
\begin{equation}
\label{eq:2}
\langle I_i\rangle
=\frac{2e}{h}
\sum_j
\int dE
\left[
\delta_{ij}
-\mathrm{Tr}
\left(
\mathcal{M}_{ij}^{\dagger}
\mathcal{M}_{ij}
\right)
\right]
f_j(E),
\end{equation}
where $\mathcal{M}_{ij}$ denotes the scattering matrix connecting terminals $j$ and $i$. Disorder at each terminal is incorporated phenomenologically through independent reflection and transmission probabilities, denoted by $\mathcal{R}_{i}$ and $\mathcal{T}_{i}$, respectively, with 
$\mathcal{R}_{i}+\mathcal{T}_{i}=1$ for $
 i \in \{1,2,3,4\}.$
The quantities $\mathcal{R}_{i}$ and $\mathcal{T}_{i}$ characterize the probabilities for an edge excitation incident on terminal $i$ to be reflected or transmitted, respectively. The corresponding scattering amplitudes are parametrized as $r_{i}=\sqrt{\mathcal{R}_{i}},
t_{i}=i\sqrt{\mathcal{T}_{i}}$ as explained in Sec. \ref{Sec. I} of SM. For the QH system, transport is mediated by a chiral edge mode. Thus, the effects of disorder at any arbitrary terminal is incorporated directly into the scattering amplitudes while probability conservation is preserved. The QH scattering amplitudes \(\mathcal{M}_{ij}\) are listed in Sec. \ref{Sec. I} of the SM.

Eq.~\eqref{eq:1} contains both equilibrium fluctuations and non-equilibrium fluctuations of current generated by voltage and temperature biases. When the reservoirs are at zero temperature, thermal noise is absent and the remaining contribution originates from the applied voltage bias; we identify this contribution as zero-temperature (ZT) shot noise. When the Büttiker probe is disconnected, the system returns to coherent transport and this 
contribution reduces to the conventional quantum shot-noise correlation, $Q_{ij}\big|_{T=0}=S_{ij}^{0}.$
For finite probe coupling, the VP condition is then imposed to account 
for the probe-induced inelastic relaxation by requiring the net charge current flowing into terminal 2 to vanish, \(\langle I_2\rangle=0\) in the QH setup as shown in Fig. \ref{fig:1}(a) and the corresponding probe voltage $V_2$ is determined self-consistently from the condition $\langle I_2\rangle=0$. We therefore obtain $S_{34}$ in the presence of inelastic scattering by evaluating the required coherent-limit cross correlations from Eq.~\eqref{eq:1} in the zero-temperature limit under an applied voltage difference.

We first consider terminal $2$ as VP for calculating $\Delta_T$ noise. The electrochemical potentials of all four reservoirs are set equal, $V_1=V_2=V_3=V_4=0$, while the reservoir temperatures are set to $T_1=T+\Delta T/2$ and $T_2=T_3=T_4=T-\Delta T/2$. Thus, the average charge currents vanish at all terminals, $\langle I_1\rangle=\langle I_2\rangle=\langle I_3\rangle=\langle I_4\rangle=0$, as required for a purely temperature-driven transport configuration. In this configuration, the VP temperature is externally fixed at $T_2=T-\Delta T/2$, equal to the temperatures of terminals $3$ and $4$, since the VP constraint requires only the vanishing of the average charge current. We then evaluate the cross correlation $\Delta_T^{34}$.

We now treat terminal 2 as a VTP, imposing simultaneous vanishing of its mean charge and heat currents, i.e., $\langle I_2\rangle=\langle J_2\rangle=0$. Requiring zero charge current at every terminal fixes all electrochemical potentials to a common value, which is equal to zero. We take the temperatures of the terminals as $T_1=T+\Delta T/2$ and $T_3=T_4=T-\Delta T/2$, while the inelastic probe temperature is allowed to adjust self-consistently and is given as $T_2=T+\delta T_2$. The probe temperature variation $\delta T_2$ is determined by imposing the heat-current condition $\langle J_2\rangle=0$. The three configurations considered in the present work, together with their corresponding voltage, temperature, and probe conditions, are summarized in Table~\ref{tab:noise_configurations}. Using this common scattering framework, we can evaluate voltage bias-induced ZT shot noise and temperature bias-induced $\Delta_T$ noise under both VP and VTP constraints.

For the QSH system, the two-terminal current correlations contain contributions from the two spin sectors. We therefore resolve the noise into spin components and write
$Q_{ij}
= \sum_{\sigma,\sigma'}
Q_{ij}^{\sigma\sigma'}.$
For spin-conserving QSH transport, the relevant charge-current noise can equivalently be organized into the independent spin sectors,
$Q_{ij}
=Q_{ij}^{\uparrow\uparrow}
+
Q_{ij}^{\downarrow\downarrow}.$
The spin-resolved noise correlation is,
\begin{equation}
\label{eq:4}
\begin{split}
Q_{ij}^{\sigma\sigma'}
=&
\frac{G_0}{2}
\sum_{\rho,\rho'}
\sum_{\gamma,\delta}
\int dE\,
\mathcal{A}_{\gamma\delta}^{\sigma\sigma';(i)}
\mathcal{A}_{\delta\gamma}^{\sigma'\sigma;(j)}
\\
&\times
\left[
f_\gamma(E)\bigl(1-f_\delta(E)\bigr)
+
\bigl(1-f_\gamma(E)\bigr)f_\delta(E)
\right].
\end{split}
\end{equation}
where
$
\mathcal{A}_{\gamma\delta}^{\sigma\sigma';(i)}
=
\delta_{i\gamma}\delta_{i\delta}
\delta_{\sigma\rho}\delta_{\sigma'\rho'}
-
\mathcal{M}_{i\gamma}^{\rho\sigma\dagger}
\mathcal{M}_{i\delta}^{\rho'\sigma'}.$
Here, $\mathcal{M}_{i\gamma}^{\rho\sigma}$ is the scattering amplitude for an electron incident from terminal $\gamma$ carrying spin \(\sigma\), and detected at terminal \(i\) in the spin state \(\rho\). The spin-resolved average current is correspondingly given by
\begin{equation}
\label{eq:5}
\langle I_i^\sigma\rangle
=
\frac{e}{h}
\sum_{j}
\int dE\,
\left[
\delta_{ij}
-
\mathrm{Tr}
\left(
\mathcal{M}_{ij}^{\sigma \sigma \dagger}\mathcal{M}_{ij}^{\sigma \sigma }
\right)
\right]
f_j(E).
\end{equation}
The charge current at terminal \(i\) follows by adding the contributions from both spin channels,
$\langle I_i\rangle
=
\sum_\sigma
\langle I_i^\sigma\rangle.$

The same configurations and probe conditions considered for the QH system are followed for the QSH system. In particular, we calculate both ZT shot noise and $\Delta_T$ noise under the VP and VTP conditions using the corresponding voltage and temperature configurations described in Table \ref{tab:noise_configurations}.

Inelastic scattering is introduced by coupling the edge modes to probe 2 through the triangular scatterer shown in Fig.~\ref{fig:1}. The coupling between the conducting system and the probe is characterized by the inelastic parameter `$\epsilon$' \cite{PhysRevB.72.125320}. The transmission amplitude from the conducting system into the inelastic probe is taken to be $p=i\sqrt{\epsilon},$ while the corresponding reflection amplitude is $
q=\sqrt{1-\epsilon}.$ These amplitudes satisfy $|p|^{2}+|q|^{2}=1,$ ensuring probability conservation at the scatterer. The scattering matrices for the QH and QSH geometries are derived in Sec. \ref{Sec. I} of the SM, and The corresponding amplitudes are listed in Eqs. (\ref{eq:4supp}) and (\ref{eq:9supp}) for the QH and QSH cases, respectively, in Secs. \ref{Sec. I} A and \ref{Sec. I} B of the SM.

The coupling parameter \(\epsilon\) controls how strongly the conducting edge is coupled to the inelastic reservoir. At \(\epsilon=0\), the probe is completely decoupled and transport is entirely coherent. As $\epsilon$ increases, an increasing fraction of the edge-state amplitude is coupled to the probe, progressively enhancing inelastic scattering. The limit $\epsilon=1$ corresponds to maximum coupling to the inelastic probe. Thus, varying $\epsilon$ continuously interpolates between the coherent limit and the maximally inelastic regime.

The quantum shot-noise cross correlation between terminals $3$ and $4$ in the presence of the voltage probe can be expressed in terms of the intrinsic noise correlations as~\cite{mani2017probing} (see also Sec.~\ref{Sec. II} of the SM for the derivation),
\begin{equation}
\label{eq:probeVPshot}
\begin{split}
S_{34}
={}&
S_{34}^{(0)}
-\frac{G_{32}}{G_{22}}S_{24}^{(0)}
-\frac{G_{42}}{G_{22}}S_{23}^{(0)}
+\frac{G_{32}G_{42}}{G_{22}^{2}}S_{22}^{(0)}.
\end{split}
\end{equation}
Here, \(G_{ij}\) is the linear-response coefficient connecting the current at terminal \(i\) with the applied voltage at terminal \(j\). The first term represents the intrinsic noise correlation, evaluated before incorporating the probe-induced voltage feedback, whereas the other terms describe the additional correlations generated by the probe-voltage fluctuations and its self-consistent adjustment to enforce \(\langle I_2\rangle=0\). The resulting analytical expression for $S_{34}$ is given in the End Matter.

An analogous decomposition applies to the temperature bias-induced $\Delta_T$-noise cross-correlation between terminals 3 and 4, which takes the form
\begin{equation}
\label{eq:general_DT34_probe}
\Delta_T^{34}
=
\Delta_{T,0}^{34}
-\frac{G_{32}}{G_{22}}\Delta_{T,0}^{24}
-\frac{G_{42}}{G_{22}}\Delta_{T,0}^{23}
+\frac{G_{32}G_{42}}{G_{22}^{2}}\Delta_{T,0}^{22}.
\end{equation}
Here, $\Delta_{T,0}^{ij}$ denotes the intrinsic temperature-driven noise correlation, evaluated before incorporating the probe-induced voltage feedback. The VP and VTP configurations impose different self-consistency conditions on the probe and consequently lead to different analytical expressions for $\Delta_T^{34}$. The corresponding expressions for both configurations are provided in the End Matter.

To establish a direct connection between shot noise and temperature-driven noise, we introduce the following dimensionless quantities:
\begin{equation}
\label{eq:dimensionless_noise}
\begin{split}
S_{34}&=s\,G_0eV,\\
\Delta_T^{34}(\mathrm{VP})&=
d_{\mathrm{VP}}\,G_0k_BT\frac{\pi^2-6}{18}
\left(\frac{\Delta T}{T}\right)^2,\\
\Delta_T^{34}(\mathrm{VTP})&=
d_{\mathrm{VTP}}\,G_0k_BT\frac{\pi^2-6}{18}
\left(\frac{\Delta T}{T}\right)^2.
\end{split}
\end{equation}
The dimensionless coefficients $s$, $d_{\mathrm{VP}}$, and $d_{\mathrm{VTP}}$, which contain the respective reservoir-pair contributions and their probe-induced corrections, are explicitly given in the End Matter. These coefficients are related by
\begin{equation}
\label{eq:noise_relation}
\begin{split}
d_{\mathrm{VP}}
&=
s+\eta
\left(
\widetilde{\mathcal C}_{34}^{12}
-\widetilde{\mathcal C}_{34}^{23}
-\widetilde{\mathcal C}_{34}^{24}
\right),\\
d_{\mathrm{VTP}}
&=
s-\eta(1-\eta)
\left(
\widetilde{\mathcal C}_{34}^{12}
+\widetilde{\mathcal C}_{34}^{23}
+\widetilde{\mathcal C}_{34}^{24}
\right),
\end{split}
\end{equation}
where $\eta=-G_{21}/G_{22}$ and $\widetilde{\mathcal C}_{34}^{\gamma\delta}$ are the probe-induced reservoir-pair correlation coefficients defined in the End Matter.

These relations reveal that the behavior of shot noise and $\Delta_T$ noise are governed entirely by their respective dimensionless coefficients, $s$, $d_{\mathrm{VP}}$, and $d_{\mathrm{VTP}}$. Although the two types of noise share the same underlying probe-induced correlations, the different weights with which these correlations enter the VP and VTP configurations can produce markedly different responses to inelastic scattering. In particular, the signs of $d_{\mathrm{VP}}$ and $d_{\mathrm{VTP}}$ are not determined by $s$ alone; they also depend on the additional reservoir-pair contributions appearing in Eq.~\eqref{eq:noise_relation}. These contributions can reinforce or oppose the shot-noise term. Whenever the net additional contribution has a sign opposite to $s$ and becomes larger in magnitude than $|s|$, the corresponding $\Delta_T$-noise coefficient changes sign. Thus, a sign reversal of $\Delta_T$ noise can occur even when the shot-noise cross correlation retains its original sign. This distinction is important: the sign of the shot-noise cross correlation alone does not determine the sign of the temperature-driven cross correlation. Rather, their contrasting behavior reflects the different combinations of reservoir-pair correlations selected by the respective probe constraints.

For the QSH setup, the total shot-noise and temperature-driven cross correlations are obtained by summing the contributions from the two independent spin-conserving channels,
\begin{equation}
S_{34}=\sum_{\sigma\in\{\uparrow,\downarrow\}}S_{34}^{\sigma\sigma},
\qquad
\Delta_T^{34}=\sum_{\sigma\in\{\uparrow,\downarrow\}}
\Delta_T^{34;\sigma\sigma},
\end{equation}
since spin-flip scattering is absent. The corresponding analytical expressions and dimensionless coefficients are also given in the End Matter.

\begin{figure*}
\centering
\includegraphics[width=1.00\linewidth]{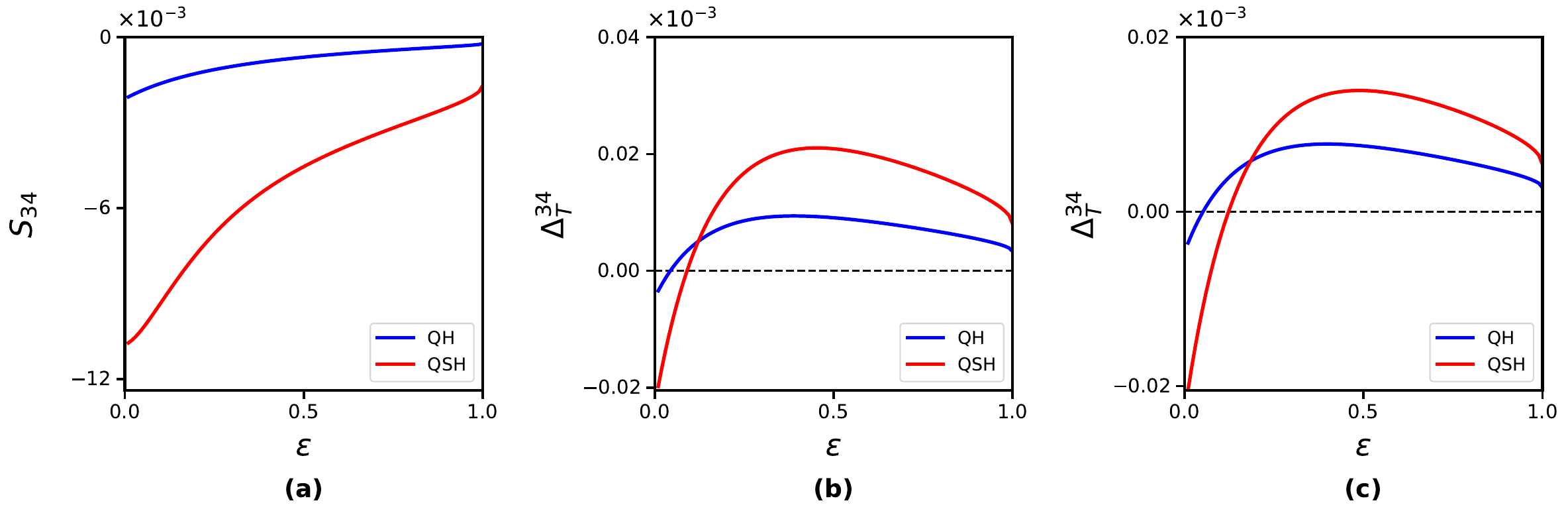}
\caption{(a) Zero-temperature shot-noise correlation \(S_{34}\) (in units of $\frac{4e^2}{h}eV$), (b) $\Delta_T$-noise cross correlation
$\Delta_T^{34}$ (in units of $\frac{4e^2}{h}k_B T$) for the voltage-probe (VP) configuration, and
(c) $\Delta_T$-noise cross correlation $\Delta_T^{34}$ (in units of $\frac{4e^2}{h}k_B T$) for the
voltage-temperature-probe (VTP) configuration, as function of the
inelastic probe coupling $\epsilon$ for QH (blue) and QSH (red) edge
transport. Reflection probabilities at the disordered terminals are: $R_1=0.9$, $R_2=0.4$, $R_3=0.2$, and $R_4=0.8$. For (b) and (c),
$T=10\,\mathrm{K}$ and $\Delta T=0.1T$.}
\label{fig:2}
\end{figure*}

\textit{Results and Analysis---} We begin by investigating how probe-induced inelastic scattering modifies the zero-temperature shot-noise cross correlation measured between terminals 3 and 4. We select terminals 3 and 4 because their mutual correlation offers particularly useful information about the transport mechanisms in the system. The
results for the QH and QSH systems are shown in Fig.~\ref{fig:2}(a). The degree of inelastic relaxation is tuned through the coupling parameter \(\epsilon\). Fig.~\ref{fig:2}(a) shows that the shot-noise cross
correlation $S_{34}$ remains negative for both QH and QSH edge transport
throughout the entire range of $\epsilon$. For the QH system, the magnitude
of the negative correlation decreases continuously as $\epsilon$ increases,
with $S_{34}$ approaching zero in the maximal inelastic scattering limit. The QSH
correlation exhibits the same qualitative behavior, although its magnitude
is substantially larger over the range of coupling.
Importantly, no sign reversal occurs for either QH or QSH edge modes.
Therefore, the ZT shot noise remains sign-definite despite the continuous increase in inelastic scattering.

We next consider the temperature-driven $\Delta_T$ noise cross correlation.
In contrast to the shot-noise, $\Delta_T^{34}$ exhibits a
qualitative change with increasing inelastic scattering. Figure~\ref{fig:2}(b)
shows the $\Delta_T$ noise correlation obtained with the voltage-probe (VP)
configuration. In the coherent limit, $\epsilon=0$, the correlation is
negative for both QH and QSH setups. Upon increasing $\epsilon$, the
correlation changes sign approximately around $\epsilon = 0.044$ for QH and $\epsilon = 0.090$ for QSH setup. It subsequently becomes positive and reaches a maximum at an
intermediate value of $\epsilon$, before decreasing again at stronger
coupling. Nevertheless, the correlation remains positive at $\epsilon=1$.
The QSH correlation follows the same qualitative evolution as the QH
correlation, with a larger magnitude throughout the positive-correlation
regime. Thus, increasing the strength of inelastic scattering drives the
temperature-induced current correlations from a negative to a positive
correlation, in sharp contrast to the sign-definite behavior of the
corresponding shot noise as evident from the shot-noise response in Fig. \ref{fig:2}(a).

The temperature-driven correlation displays a comparable evolution under the voltage-temperature-probe (VTP) condition, as shown
in Fig.~\ref{fig:2}(c). At $\epsilon=0$, $\Delta_T^{34}$ is again negative
for both QH and QSH systems. With increasing $\epsilon$, the correlation
increases, changes sign approximately around $\epsilon = 0.052$ for QH and $\epsilon = 0.123$ for QSH, and becomes positive. The positive correlation
reaches a maximum at an intermediate inelastic scattering and subsequently
decreases as $\epsilon$ approaches unity. The QSH result again exhibits a larger
positive correlation than the QH result for most of the inelastic scattering parameter regimes. Hence, the sign reversal of
$\Delta_T^{34}$ is not specific to the VP configuration: it persists when
the probe is additionally required to carry zero average heat current.

Fig.~\ref{fig:2} reveals the central
result of this analysis. The quantum shot-noise cross correlation $S_{34}$
remains negative throughout the entire evolution from the coherent limit
to strong probe coupling, whereas the temperature-driven $\Delta_T$
correlation changes sign from negative to positive as the inelastic
scattering strength is increased. This qualitative distinction is observed
for both QH and QSH edge transport and for both VP and VTP configurations.
Thus, the two noise observables respond differently to the same
probe-induced inelastic scattering: conventional ZT shot noise remains
sign-definite, while $\Delta_T$ noise develops a positive correlation that
is absent in the shot-noise response. The result demonstrates that
temperature-driven fluctuations provide information about the evolution of
nonequilibrium current correlations that is not seen in ZT
shot noise alone. The corresponding results are summarized in
Table~\ref{table1}. The precise sign and magnitude of these correlations depend on the system parameters and probe configuration. 

The significance and novelty of our findings lie in three important aspects. First, we establish a clear distinction between conventional voltage-driven shot noise and temperature-driven $\Delta_T$ noise, demonstrating that these two nonequilibrium noise responses can exhibit qualitatively different behaviors under inelastic relaxation. Second, while the influence of voltage probes (VPs) on shot-noise correlations has been investigated previously~\cite{PhysRevB.62.7454, mani2017probing}, the effects of both VPs and voltage-temperature probes (VTPs) on $\Delta_T$-noise correlations have not yet received a systematic investigation. Our analysis presents a systematic comparison of temperature-driven noise correlations under both probe constraints in QH and QSH geometries.
Most importantly, we derive, for the first time, an exact analytical relation between shot-noise and $\Delta_T$-noise cross correlations within the energy-independent-scattering and linear-response regime. This relation expresses both observables in terms of the same probe-induced reservoir-pair correlations, while identifying the additional probe-mediated contributions that distinguish their respective responses. It explicitly demonstrates how these additional contributions can drive $\Delta_T$ noise through a sign reversal when they outweigh the shot-noise contribution, even though the corresponding shot-noise cross correlation remains negative. Thus, the sign reversal is not simply an independent numerical observation; it follows from the distinct weighting of the underlying reservoir-pair correlations imposed by the probe constraints.
Finally, we demonstrate this contrasting behavior in both QH and QSH systems: the shot-noise cross correlation remains negative as inelastic scattering increases, whereas the corresponding $\Delta_T$-noise cross correlation changes sign for both VP and VTP configurations. Our findings identify $\Delta_T$ noise as a complementary and particularly sensitive means of detecting inelastic relaxation, revealing qualitative changes in nonequilibrium current correlations that cannot be inferred from the sign of conventional shot noise alone.

\begin{table}
\caption{Sign reversal of charge-current correlations under tunable
inelastic scattering. The symbol $\checkmark$ denotes the
presence of a sign reversal upon increasing $\epsilon$, while
$\times$ denotes the absence of a sign reversal.}
\label{table1}
\begin{ruledtabular}
\begin{tabular}{lccc}
\textbf{Setup} &
\boldmath{$S_{34}(\mathrm{VP})$} &
\boldmath{$\Delta_T^{34}(\mathrm{VP})$} &
\boldmath{$\Delta_T^{34}(\mathrm{VTP})$} \\
\hline
QH  & $\times$ & $\checkmark$ & $\checkmark$ \\
QSH & $\times$ & $\checkmark$ & $\checkmark$
\end{tabular}
\end{ruledtabular}
\end{table}

\textit{Experimental Realization and Conclusion---}
The setups considered in this work are directly compatible with experimentally
established platforms for topological mesoscopic transport. Quantum Hall edge
states can be realized in high-mobility two-dimensional electron gases
subjected to a strong perpendicular magnetic field, while quantum spin Hall
transport can be implemented in two-dimensional topological-insulator
heterostructures, such as HgTe/CdTe quantum wells
~\cite{PhysRevLett.45.494,doi:10.1126/science.1133734,konig2007quantum,roth2009nonlocal}.
The inelastic probe can be implemented by coupling the
conducting region to an additional reservoir whose voltage, and temperature are adjusted to satisfy the appropriate zero-current
conditions. Such a probe configuration provides a practical route to
continuously tune the strength of inelastic scattering while retaining direct
access to the currents flowing through the terminals.

Quantum shot-noise measurements have been demonstrated in established mesoscopic transport experiments.~\cite{PhysRevLett.79.2526,de_Picciotto_1998}. In the low-temperature limit, equilibrium thermal fluctuations become small relative to the nonequilibrium noise generated by an applied voltage bias, allowing the measured noise to approach the quantum shot-noise regime considered here. Accordingly, \(S_{34}\) can be determined by measuring the correlated fluctuations of the currents at detector terminals 3 and 4.

The $\Delta_T$-noise contribution can be isolated by comparing the measured current cross-correlation in the presence of a thermal bias with a reference measurement taken without heating, with every reservoir returned to the reference temperature \(T-\Delta T/2\). For the VTP configuration, the first-order Johnson-noise contributions from the heated terminal and the warmed probe cancel in this difference, leaving the temperature-driven $\Delta_T$ noise considered here. For the VP configuration, however, a first-order thermal contribution remains because the probe temperature is externally fixed at the base temperature. This contribution must therefore be separately accounted for using the measured conductances and reservoir temperatures. The proposed differential measurement thus provides a route to probing temperature-driven noise correlations, with the VTP configuration offering a direct realization of the $\Delta_T$ noise considered in our calculations. The experimental realization of a voltage probe has been demonstrated in an electronic Mach--Zehnder interferometer using a floating Ohmic contact, which acts as a tunable which-path detector and enables controlled decoherence of quantum interference~\cite{PhysRevLett.102.236802}. The implementation of a voltage-temperature probe (VTP), which additionally requires the probe temperature to be adjusted such that the net heat current vanishes, introduces an additional thermal constraint compared with a voltage probe.

The central result of this work is the qualitatively different response of
charge-current correlations to increasing inelastic scattering. The sign reversal therefore demonstrates that temperature-driven fluctuations can reveal a qualitative evolution of nonequilibrium current correlations that remains hidden in conventional shot noise. Beyond this contrasting behaviour, we establish an exact analytical relation between conventional shot-noise and temperature-driven \(\Delta_T\)-noise cross correlations within the energy-independent-scattering and linear-response regime. This relation connects the two observables through their common underlying probe-induced reservoir-pair correlations, while identifying the additional probe-mediated contributions that distinguish their responses. It reveals why conventional shot noise can remain negative even when the underlying nonlocal current correlations undergo a qualitative change, whereas \(\Delta_T\) noise captures this evolution through a sign reversal. Thus, \(\Delta_T\) noise provides access to changes in nonequilibrium correlations that may remain concealed in conventional shot-noise measurements. For both QH
and QSH systems, the conventional zero-temperature shot-noise cross
correlation $S_{34}$ remains negative as the probe coupling $\epsilon$ is
increased from the coherent limit to the strongly coupled regime. Thus,
although inelastic scattering continuously modifies the transport and the
magnitude of the current correlations, conventional shot noise does not
undergo a qualitative change in sign. In contrast, the temperature-driven
$\Delta_T$ noise exhibits a pronounced qualitative change. Starting from a
negative correlation in the coherent limit, $\Delta_T^{34}$ increases with
the probe coupling, crosses zero, and becomes positive as the strength of
inelastic scattering is increased. In the VP configuration, the temperature of terminal 2 is fixed externally and is not determined by a heat-current constraint. Thus, unlike the VTP configuration, the voltage probe can exchange heat with its environment. This behavior is observed for both QH
and QSH edge transport and persists for both voltage-probe and
voltage-temperature-probe configurations.

\textit{Acknowledgments---}Claude Opus 5.5 was used to proofread and revise the manuscript.

\bibliography{apssamp}

\clearpage

\section*{END MATTER}

\textit{Analytical relation between shot noise and $\Delta_T$ noise---}
We establish an analytical connection between the conventional
quantum shot-noise cross correlation $S_{34}$ and the
temperature-driven noise cross correlation $\Delta_T^{34}$.
Although both observables describe correlations between current
fluctuations at terminals 3 and 4, their dependence on the
reservoir-pair correlations is different. We show that this
difference allows $\Delta_T$ noise to exhibit a sign reversal
that is absent in the corresponding shot-noise cross correlation.

We consider a four-terminal geometry in which terminal 2 acts
as an inelastic probe, while terminals 1, 3, and 4 are the
physical terminals. The voltage probe (VP) imposes a vanishing
average charge current, $\langle I_2\rangle=0$, whereas the
voltage-temperature probe (VTP) additionally satisfies
$\langle J_2\rangle=0$, where $J_2$ is the heat current at
terminal 2. The shot-noise cross correlation in the presence
of the probe is obtained from the intrinsic noise correlations
through the probe-induced voltage feedback,
\begin{equation}
\begin{split}
S_{34}={}&S_{34}^{(0)}
-\frac{G_{32}}{G_{22}}S_{24}^{(0)}
-\frac{G_{42}}{G_{22}}S_{23}^{(0)}
+\frac{G_{32}G_{42}}{G_{22}^{2}}S_{22}^{(0)}.
\end{split}
\label{eq:EM_shot_feedback}
\end{equation}
Here, $G_{ij}$ denotes the linear-response conductance relating
the current in terminal $i$ to the voltage applied at terminal
$j$. The superscript $(0)$ denotes the intrinsic noise
correlation evaluated before incorporating the probe-induced
voltage feedback. The remaining terms account for the
fluctuations associated with the probe and the self-consistent
adjustment of its voltage required by $\langle I_2\rangle=0$.

To express the resulting correlation compactly, we introduce
the probe-induced reservoir-pair coefficients
\begin{equation}
\begin{split}
\widetilde{\mathcal C}_{34}^{\gamma\delta}
={}&\mathcal C_{34}^{\gamma\delta}
-\frac{G_{32}}{G_{22}}\mathcal C_{24}^{\gamma\delta}
-\frac{G_{42}}{G_{22}}\mathcal C_{23}^{\gamma\delta}
+\frac{G_{32}G_{42}}{G_{22}^{2}}
\mathcal C_{22}^{\gamma\delta},
\end{split}
\label{eq:EM_Ctilde}
\end{equation}
where $\gamma,\delta$ label the reservoir pair and
$\mathcal C_{ij}^{\gamma\delta}$ are the corresponding
scattering coefficients for the QH configuration, which are given in Eq. (\ref{eq:C_coefficients_PM}) of
Sec.~\ref{Sec. III} of the SM. Using
$\eta=-G_{21}/G_{22}$, the shot-noise cross correlation as given in Eq. (\ref{eq:EM_shot_compact}) of SM becomes
\begin{equation}
\begin{split}
S_{34}=G_0eV\Big[
&(1-\eta)\widetilde{\mathcal C}_{34}^{12}
+\widetilde{\mathcal C}_{34}^{13}
+\widetilde{\mathcal C}_{34}^{14}+\eta\left(
\widetilde{\mathcal C}_{34}^{23}
+\widetilde{\mathcal C}_{34}^{24}
\right)
\Big].
\end{split}
\label{eq:EM_shot_compact1}
\end{equation}
For the QSH configuration, the total
correlation is obtained by summing over the two independent
spin-conserving channels,
\begin{equation}
S_{34}=\sum_{\sigma\in\{\uparrow,\downarrow\}}
S_{34}^{\sigma\sigma},
\end{equation}
since spin-flip scattering is absent.

\begin{figure*}
\centering
\includegraphics[width=1.00\linewidth]{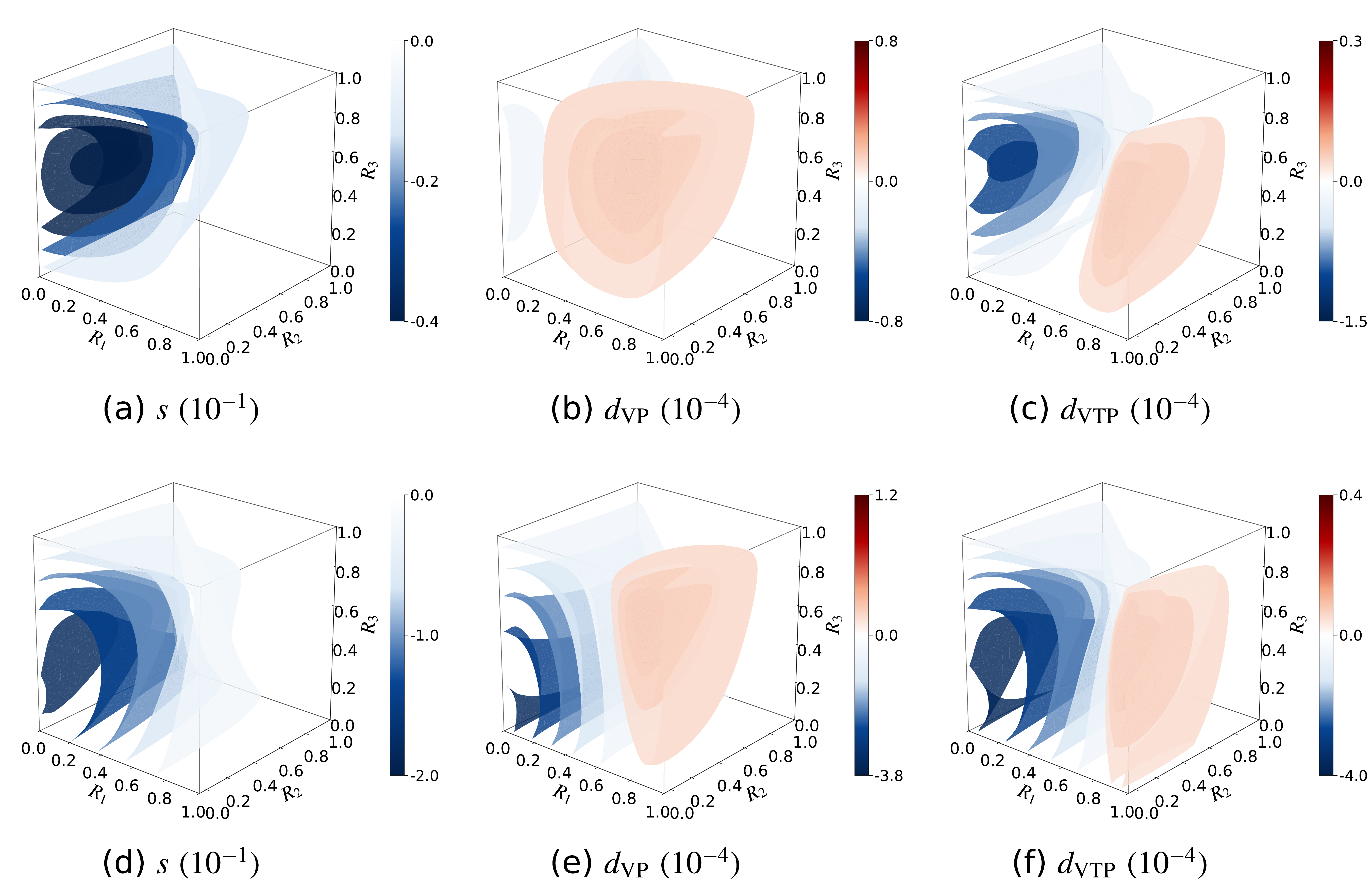}
\caption{Three-dimensional profiles of (a) \(s\), (b) \(d_{\mathrm{VP}}\), and (c) \(d_{\mathrm{VTP}}\) for the quantum Hall (QH) setup, and (d) \(s\), (e) \(d_{\mathrm{VP}}\), and (f) \(d_{\mathrm{VTP}}\) for the quantum spin Hall (QSH) setup, as functions of \(R_1\), \(R_2\), and \(R_3\). The results are obtained for \(R_4=0.9\) and \(\epsilon=0.8\). The colour bars indicate the magnitude and sign of the corresponding noise correlations.}
\label{fig:3}
\end{figure*}


We now derive the corresponding expressions for
temperature-driven $\Delta_T$ noise. For the VP configuration, the
probe temperature is externally fixed, whereas for the VTP
configuration it is determined self-consistently by the
zero-heat-current condition. In the latter case, writing
$T_2=T+\delta T_2$ and $\delta T_2=\zeta_T\Delta T$, the
condition $\langle J_2\rangle=0$ gives
\begin{equation}
\zeta_T=
\frac{-K_{21}+K_{23}+K_{24}}{2K_{22}},
\label{eq:EM_zeta}
\end{equation}
where $K_{ij}$ denotes the thermal conductance. For
energy-independent scattering, the Wiedemann--Franz relation
$K_{ij}=L_0TG_{ij}$ holds. Using charge conservation,
$G_{21}+G_{22}+G_{23}+G_{24}=0$, and
$\eta=-G_{21}/G_{22}$, we obtain
\begin{equation}
\zeta_T=\eta-\frac{1}{2}.
\label{eq:EM_zeta_eta}
\end{equation}
Thus, the temperature response of the VTP is directly
determined by the same parameter $\eta$ that characterizes
the voltage response of the probe.

The temperature-driven noise cross correlation in the
presence of the probe has the same feedback structure as
Eq.~(\ref{eq:EM_shot_feedback}), with the intrinsic shot-noise
correlations replaced by the corresponding intrinsic
temperature-driven correlations:
\begin{equation}
\begin{split}
\Delta_T^{34}={}&\Delta_{T,0}^{34}
-\frac{G_{32}}{G_{22}}\Delta_{T,0}^{24}
-\frac{G_{42}}{G_{22}}\Delta_{T,0}^{23}+\frac{G_{32}G_{42}}{G_{22}^{2}}
\Delta_{T,0}^{22}.
\end{split}
\label{eq:EM_DT_feedback}
\end{equation}
Here, $\Delta_{T,0}^{ij}$ denotes the intrinsic
temperature-driven noise correlation before incorporating
the probe-induced voltage feedback. Substituting the
corresponding intrinsic correlations for the VP (see, Eq. (\ref{eq:DT_VP_compact}) of Sec. \ref{Sec. III} of SM) and VTP (see, Eq. (\ref{eq:DT_VTP_compact}) of Sec. \ref{Sec. III} of SM)
configurations, respectively, gives the following compact
expressions for the QH system:
\begin{subequations}
\label{eq:EM_DT_compact}
\begin{align}
\Delta_T^{34}(\mathrm{QH;VP})
={}&G_0 k_BT\frac{\pi^2-6}{18}
\left(\frac{\Delta T}{T}\right)^2
\Big[
\widetilde{\mathcal C}_{34}^{12}
+\widetilde{\mathcal C}_{34}^{13}
+\widetilde{\mathcal C}_{34}^{14}
\Big],
\\
\Delta_T^{34}(\mathrm{QH;VTP})
={}&G_0 k_BT\frac{\pi^2-6}{18}
\left(\frac{\Delta T}{T}\right)^2
\Big[
(1-\eta)^2\widetilde{\mathcal C}_{34}^{12}
+\widetilde{\mathcal C}_{34}^{13}
+\widetilde{\mathcal C}_{34}^{14}
\nonumber\\
&\qquad+\eta^2\left(
\widetilde{\mathcal C}_{34}^{23}
+\widetilde{\mathcal C}_{34}^{24}
\right)
\Big].
\end{align}
\end{subequations}
The corresponding QSH expressions retain the same analytical
structure, with the total temperature-driven noise obtained
by summing over the two spin-conserving channels,
$\Delta_T^{34}=\sum_{\sigma\in\{\uparrow,\downarrow\}}
\Delta_T^{34;\sigma\sigma}$.

The above expressions allow us to establish an explicit
analytical relation between shot noise and temperature-driven
noise. Defining the dimensionless quantities
\begin{equation}
s=\frac{S_{34}}{G_0eV},\,\,
d_{\mathrm{VP}}=
\frac{\Delta_T^{34}(\mathrm{VTP})}
{G_0 k_BT\frac{\pi^2-6}{18}
(\Delta T/T)^2},\,\,d_{\mathrm{VTP}}=
\frac{\Delta_T^{34}(\mathrm{VTP})}
{G_0 k_BT\frac{\pi^2-6}{18}
(\Delta T/T)^2}
\label{eq:EM_dimensionless}
\end{equation}
and using Eqs.~(\ref{eq:EM_shot_compact1}) and (\ref{eq:EM_DT_compact}), we obtain
\begin{equation}
\begin{split}
d_{\mathrm{VP}}
&=s+\eta
\left(
\widetilde{\mathcal C}_{34}^{12}
-\widetilde{\mathcal C}_{34}^{23}
-\widetilde{\mathcal C}_{34}^{24}
\right),\\
d_{\mathrm{VTP}}
&=s-\eta(1-\eta)
\left(
\widetilde{\mathcal C}_{34}^{12}
+\widetilde{\mathcal C}_{34}^{23}
+\widetilde{\mathcal C}_{34}^{24}
\right).
\end{split}
\label{eq:EM_relation_VTP}
\end{equation}

The distinct microscopic combinations entering Eqs.~(\ref{eq:EM_shot_compact1}) and (\ref{eq:EM_DT_compact}) have a profound consequence for the sign of the measured noise correlations. While the conventional shot-noise cross correlation \(S_{34}\) remains negative, the temperature-driven correlation \(\Delta_T^{34}\) can change sign as the inelastic-scattering strength is varied. This behaviour originates from the competition among probe-induced reservoir-pair correlations, which can contribute with different signs and carry different weights in the two observables. Their relative contributions therefore evolve differently with increasing inelastic scattering, allowing \(\Delta_T^{34}\) to pass through zero without a corresponding sign reversal in \(S_{34}\). Moreover, the probe constraint controls this competition: a voltage probe (VP) maintains a fixed probe temperature, whereas a voltage-temperature probe (VTP) responds self-consistently to both charge and heat-current conservation. The resulting difference in the probe's thermal response modifies the balance of correlations and, consequently, the sign-reversal behaviour. This mechanism is captured by the analytical relations derived within the energy-independent-scattering and linear-response regime in Eqs. (\ref{eq:EM_dimensionless}) and (\ref{eq:EM_relation_VTP}).

The resulting sign structure is further illustrated in Fig.~\ref{fig:3}, which reveals a striking distinction between conventional and temperature-driven noise correlations across both QH and QSH setups. We see that \(s\) is negative throughout the displayed parameter space, whereas both \(d_{\mathrm{VP}}\) and \(d_{\mathrm{VTP}}\) exhibit sign change. In particular, positive temperature-driven correlations coexist with negative shot-noise correlations. Upon varying the system parameters, both temperature-bias driven correlations undergo sign reversals, while the shot-noise correlation remains negative sign-definite. Thus, the sign of conventional shot noise alone cannot capture the qualitative changes in the underlying nonequilibrium correlations revealed by temperature-driven noise. This contrasting behaviour occurs for both probe constraints and in both QH and QSH configurations, establishing temperature-driven noise as a complementary and more discriminating probe of inelastic transport than conventional shot noise.

\clearpage
\onecolumngrid

\makeatletter
\renewcommand\paragraph{\@startsection{paragraph}{4}{\z@}%
            {-2.5ex\@plus -1ex \@minus -.25ex}%
            {1.25ex \@plus .25ex}%
            {\normalfont\normalsize\bfseries}}
\makeatother
\setcounter{secnumdepth}{4}
\setcounter{tocdepth}{4} 

\newcommand{\mathsym}[1]{{}}
\newcommand{\unicode}[1]{{}}

\newcounter{mathematicapage}
\definecolor{orange}{RGB}{255,127,0}
\definecolor{blue2}{RGB}{33,114,173}

\section*{Supplemental material for ``$\Delta_T$ noise reveals sign change in non-local correlations when shot noise does not"}
\begin{center}
    Sachiraj Mishra$^{1,2}$, Colin Benjamin$^{1,2}$\\
    $^1$\textit{School of Physical Sciences, National Institute of Science Education and Research, HBNI, Jatni-752050, India}\\
$^2$\textit{Homi Bhabha National Institute, Training School Complex, AnushaktiNagar, Mumbai, 400094, India}
\end{center}

\maketitle
This Supplemental Material provides the scattering-theory details underlying the QH and QSH configurations, beginning with the construction of their effective scattering matrices in Sec.~\ref{Sec. I}. In Sec.~\ref{Sec. II}, we derive the expressions for the zero-temperature quantum shot-noise cross correlation and the corresponding $\Delta_T$-noise cross correlations with voltage probe (VP) and voltage-temperature probe (VTP). In Sec.~\ref{Sec. III}, we derive the analytical expressions for the quantum shot noise and $\Delta_T$ noise in the presence of VP and VTP.

\section{Expressions for the Scattering Amplitudes in the QH and QSH Setups}
\label{Sec. I}

We construct the effective scattering amplitudes for the two systems, treating their chiral and helical transport channels separately

\subsection{Scattering amplitudes in the QH Setup}

The configuration in Fig. \ref{fig:1}(a) consists of chiral QH edge channels interacting with an inelastic scatterer. The scattering at terminals $i=1$ and $i=4$ is characterized by a reflection amplitude $r_i$ and a transmission amplitude $t_i$. Accordingly, the outgoing amplitudes $(b_i,y_i)^T$ and incoming amplitudes $(a_i,x_i)^T$ are related by
\begin{equation}
\begin{pmatrix}
b_i\\
y_i
\end{pmatrix}
=
\begin{pmatrix}
r_i & i t_i\\
i t_i & r_i
\end{pmatrix}
\begin{pmatrix}
a_i\\
x_i
\end{pmatrix},
\qquad i\in\{1,2,3,4\}.
\end{equation}

The coupling between the edge channels at the inelastic region is represented by the following scattering relation \cite{PhysRevB.72.125320},
\begin{equation}
\begin{pmatrix}
x_2\\
x_3
\end{pmatrix}
=
\begin{pmatrix}
p & q \\
q & p 
\end{pmatrix}
\begin{pmatrix}
y_1\\
y_2
\end{pmatrix},
\end{equation}

where $p = i \sqrt{\epsilon}, q = \sqrt{1-\epsilon}$. Eliminating the internal amplitudes from the terminal and probe scattering equations yields an effective matrix connecting the incoming and outgoing amplitudes at the external terminals. Explicitly,
\begin{equation}
\begin{pmatrix}
x_1\\
x_2\\
x_3\\
x_4
\end{pmatrix}
=
\begin{pmatrix}
\mathcal{M}_{11} & \mathcal{M}_{12} & \mathcal{M}_{13} & \mathcal{M}_{14}\\
\mathcal{M}_{21} & \mathcal{M}_{22} & \mathcal{M}_{23} & \mathcal{M}_{24}\\
\mathcal{M}_{31} & \mathcal{M}_{32} & \mathcal{M}_{33} & \mathcal{M}_{34}\\
\mathcal{M}_{41} & \mathcal{M}_{42} & \mathcal{M}_{43} & \mathcal{M}_{44}
\end{pmatrix}
\begin{pmatrix}
y_1\\
y_2\\
y_3\\
y_4
\end{pmatrix}.
\label{eq:QH_s_matrix_phase_momentum}
\end{equation}

The individual scattering amplitudes $\mathcal{M}_{ij}$ are obtained by solving the above set of linear scattering relations. The $s$-matrix as in Eq. (\ref{eq:QH_s_matrix_phase_momentum}) is unitary and obeys particle-hole symmetry. We derive these expressions symbolically using Mathematica~\cite{github} and they are given as,

\begin{equation}
\begin{aligned}
\mathcal{M}_{11}
&=
r_1+
\frac{
\left(q+p^2r_2-q^2r_2\right)r_3r_4t_1^2
}{
-1+qr_2+r_1\left(q+p^2r_2-q^2r_2\right)r_3r_4
},
&
\mathcal{M}_{12}
&=
\frac{
pr_3r_4t_1t_2
}{
-1+qr_2+r_1\left(q+p^2r_2-q^2r_2\right)r_3r_4
},
\\[8pt]
\mathcal{M}_{13}
&=
\frac{
\left(-1+qr_2\right)r_4t_1t_3
}{
1-qr_2-r_1\left(q+p^2r_2-q^2r_2\right)r_3r_4
},
&
\mathcal{M}_{14}
&=
\frac{
\left(-1+qr_2\right)t_1t_4
}{
1-qr_2-r_1\left(q+p^2r_2-q^2r_2\right)r_3r_4
},
\\[8pt]
\mathcal{M}_{21}
&=
\frac{
pt_1t_2
}{
-1+qr_2+r_1\left(q+p^2r_2-q^2r_2\right)r_3r_4
},
&
\mathcal{M}_{22}
&=
r_2+
\frac{
\left(q+p^2r_1r_3r_4-q^2r_1r_3r_4\right)t_2^2
}{
-1+qr_2+r_1\left(q+p^2r_2-q^2r_2\right)r_3r_4
},
\\[8pt]
\mathcal{M}_{23}
&=
\frac{
pr_1r_4t_2t_3
}{
-1+qr_2+r_1\left(q+p^2r_2-q^2r_2\right)r_3r_4
},
&
\mathcal{M}_{24}
&=
\frac{
pr_1t_2t_4
}{
-1+qr_2+r_1\left(q+p^2r_2-q^2r_2\right)r_3r_4
},
\\[8pt]
\mathcal{M}_{31}
&=
\frac{
\left(q+p^2r_2-q^2r_2\right)t_1t_3
}{
-1+qr_2+r_1\left(q+p^2r_2-q^2r_2\right)r_3r_4
},
&
\mathcal{M}_{32}
&=
\frac{
pt_2t_3
}{
-1+qr_2+r_1\left(q+p^2r_2-q^2r_2\right)r_3r_4
},
\\[8pt]
\mathcal{M}_{33}
&=
r_3+
\frac{
r_1\left(q+p^2r_2-q^2r_2\right)r_4t_3^2
}{
-1+qr_2+r_1\left(q+p^2r_2-q^2r_2\right)r_3r_4
},
&
\mathcal{M}_{34}
&=
\frac{
r_1\left(q+p^2r_2-q^2r_2\right)t_3t_4
}{
-1+qr_2+r_1\left(q+p^2r_2-q^2r_2\right)r_3r_4
},
\\[8pt]
\mathcal{M}_{41}
&=
\frac{
\left(q+p^2r_2-q^2r_2\right)r_3t_1t_4
}{
-1+qr_2+r_1\left(q+p^2r_2-q^2r_2\right)r_3r_4
},
&
\mathcal{M}_{42}
&=
\frac{
pr_3t_2t_4
}{
-1+qr_2+r_1\left(q+p^2r_2-q^2r_2\right)r_3r_4
},
\\[8pt]
\mathcal{M}_{43}
&=
\frac{
\left(-1+qr_2\right)t_3t_4
}{
1-qr_2-r_1\left(q+p^2r_2-q^2r_2\right)r_3r_4
},
&
\mathcal{M}_{44}
&=
r_4+
\frac{
r_1\left(q+p^2r_2-q^2r_2\right)r_3t_4^2
}{
-1+qr_2+r_1\left(q+p^2r_2-q^2r_2\right)r_3r_4
}.
\end{aligned}
\label{eq:4supp}
\end{equation}
\subsection{Scattering amplitudes in the QSH Setup}

For the helical-edge configuration in Fig. \ref{fig:1}(b), we construct separate scattering matrices for the two spin sectors. The terminal scattering is spin independent, but the inelastic coupling connects the counterpropagating spin-resolved edge channels. The scattering at terminals $i=1$ and $i=4$ is spin independent. For the spin-up edge channel, the outgoing amplitudes $(b_i^{\uparrow},y_i^{\uparrow})^T$ and incoming amplitudes $(a_i^{\uparrow},x_i^{\uparrow})^T$ are related by
\begin{equation}
\begin{pmatrix}
b_i^{\uparrow}\\
y_i^{\uparrow}
\end{pmatrix}
=
\begin{pmatrix}
r_i & i t_i\\
i t_i & r_i
\end{pmatrix}
\begin{pmatrix}
a_i^{\uparrow}\\
x_i^{\uparrow}
\end{pmatrix},
\qquad i\in\{1,2,3,4\}.
\end{equation}
Similarly, for the spin-down edge channel, the corresponding amplitudes satisfy
\begin{equation}
\begin{pmatrix}
b_i^{\downarrow}\\
y_i^{\downarrow}
\end{pmatrix}
=
\begin{pmatrix}
r_i & i t_i\\
i t_i & r_i
\end{pmatrix}
\begin{pmatrix}
a_i^{\downarrow}\\
x_i^{\downarrow}
\end{pmatrix},
\qquad i\in\{1,2,3,4\}.
\end{equation}

The scatterer responsible for inelastic scattering is described by \cite{PhysRevB.72.125320},
\begin{equation}
\begin{pmatrix}
x_2^{\uparrow}\\
x_3^{\uparrow}
\end{pmatrix}
=
\begin{pmatrix}
p & q \\
q & p 
\end{pmatrix}
\begin{pmatrix}
y_1^{\uparrow}\\
y_2^{\uparrow}
\end{pmatrix},\qquad \begin{pmatrix}
x_1^{\downarrow}\\
x_2^{\downarrow}
\end{pmatrix}
=
\begin{pmatrix}
p & q \\
q & p
\end{pmatrix}
\begin{pmatrix}
y_3^{\downarrow}\\
y_2^{\downarrow}
\end{pmatrix}.
\end{equation}

Combining the scattering relations at the terminals with those of the inelastic scatterer, we obtain the effective scattering matrices for the two spin sectors. The outgoing edge-mode amplitudes are related to the incoming edge-mode amplitudes according to,
\begin{equation}
\begin{pmatrix}
x_1^{\uparrow}\\
x_2^{\uparrow}\\
x_3^{\uparrow}\\
x_4^{\uparrow}
\end{pmatrix}
=
\begin{pmatrix}
\mathcal{M}_{11}^{\uparrow \uparrow} & \mathcal{M}_{12}^{\uparrow \uparrow} & \mathcal{M}_{13}^{\uparrow \uparrow} & \mathcal{M}_{14}^{\uparrow \uparrow}\\
\mathcal{M}_{21}^{\uparrow \uparrow} & \mathcal{M}_{22}^{\uparrow \uparrow} & \mathcal{M}_{23}^{\uparrow \uparrow} & \mathcal{M}_{24}^{\uparrow \uparrow}\\
\mathcal{M}_{31}^{\uparrow \uparrow} & \mathcal{M}_{32}^{\uparrow \uparrow} & \mathcal{M}_{33}^{\uparrow \uparrow} & \mathcal{M}_{34}^{\uparrow \uparrow}\\
\mathcal{M}_{41}^{\uparrow \uparrow} & \mathcal{M}_{42}^{\uparrow \uparrow} & \mathcal{M}_{43}^{\uparrow \uparrow} & \mathcal{M}_{44}^{\uparrow \uparrow}
\end{pmatrix}
\begin{pmatrix}
y_1^{\uparrow}\\
y_2^{\uparrow}\\
y_3^{\uparrow}\\
y_4^{\uparrow}
\end{pmatrix},
\qquad
\begin{pmatrix}
x_1^{\downarrow}\\
x_2^{\downarrow}\\
x_3^{\downarrow}\\
x_4^{\downarrow}
\end{pmatrix}
=
\begin{pmatrix}
\mathcal{M}_{11}^{\downarrow \downarrow} & \mathcal{M}_{12}^{\downarrow \downarrow} & \mathcal{M}_{13}^{\downarrow \downarrow} & \mathcal{M}_{14}^{\downarrow \downarrow}\\
\mathcal{M}_{21}^{\downarrow \downarrow} & \mathcal{M}_{22}^{\downarrow \downarrow} & \mathcal{M}_{23}^{\downarrow \downarrow} & \mathcal{M}_{24}^{\downarrow \downarrow}\\
\mathcal{M}_{31}^{\downarrow \downarrow} & \mathcal{M}_{32}^{\downarrow \downarrow} & \mathcal{M}_{33}^{\downarrow \downarrow} & \mathcal{M}_{34}^{\downarrow \downarrow}\\
\mathcal{M}_{41}^{\downarrow \downarrow} & \mathcal{M}_{42}^{\downarrow \downarrow} & \mathcal{M}_{43}^{\downarrow \downarrow} & \mathcal{M}_{44}^{\downarrow \downarrow}
\end{pmatrix}
\begin{pmatrix}
y_1^{\downarrow}\\
y_2^{\downarrow}\\
y_3^{\downarrow}\\
y_4^{\downarrow}
\end{pmatrix}.
\label{eq:QSH_s_matrix_phase_momentum}
\end{equation}

The individual scattering amplitudes $\mathcal{M}_{ij}^{\uparrow \uparrow}$ and $\mathcal{M}_{ij}^{\downarrow \downarrow}$ are obtained by solving the above set of linear scattering relations. The $s$-matrix as in Eq. (\ref{eq:QSH_s_matrix_phase_momentum}) are unitary and particle-hole symmetric. We derive these expressions symbolically using Mathematica~\cite{github} and they are given as,

\begin{equation}
\begin{aligned}
\mathcal{M}_{11}^{\uparrow \uparrow}
&=
r_1+
\frac{
\left(q+p^2r_2-q^2r_2\right)r_3r_4t_1^2
}{
-1+qr_2+r_1\left(q+p^2r_2-q^2r_2\right)r_3r_4
},
&
\mathcal{M}_{12}^{\uparrow \uparrow}
&=
\frac{
pr_3r_4t_1t_2
}{
-1+qr_2+r_1\left(q+p^2r_2-q^2r_2\right)r_3r_4
},
\\[8pt]
\mathcal{M}_{13}^{\uparrow \uparrow}
&=
\frac{
\left(-1+qr_2\right)r_4t_1t_3
}{
1-qr_2-r_1\left(q+p^2r_2-q^2r_2\right)r_3r_4
},
&
\mathcal{M}_{14}^{\uparrow \uparrow}
&=
\frac{
\left(-1+qr_2\right)t_1t_4
}{
1-qr_2-r_1\left(q+p^2r_2-q^2r_2\right)r_3r_4
},
\\[8pt]
\mathcal{M}_{21}^{\uparrow \uparrow}
&=
\frac{
pt_1t_2
}{
-1+qr_2+r_1\left(q+p^2r_2-q^2r_2\right)r_3r_4
},
&
\mathcal{M}_{22}^{\uparrow \uparrow}
&=
r_2+
\frac{
\left(q+p^2r_1r_3r_4-q^2r_1r_3r_4\right)t_2^2
}{
-1+qr_2+r_1\left(q+p^2r_2-q^2r_2\right)r_3r_4
},
\\[8pt]
\mathcal{M}_{23}^{\uparrow \uparrow}
&=
\frac{
pr_1r_4t_2t_3
}{
-1+qr_2+r_1\left(q+p^2r_2-q^2r_2\right)r_3r_4
},
&
\mathcal{M}_{24}^{\uparrow \uparrow}
&=
\frac{
pr_1t_2t_4
}{
-1+qr_2+r_1\left(q+p^2r_2-q^2r_2\right)r_3r_4
},
\\[8pt]
\mathcal{M}_{31}^{\uparrow \uparrow}
&=
\frac{
\left(q+p^2r_2-q^2r_2\right)t_1t_3
}{
-1+qr_2+r_1\left(q+p^2r_2-q^2r_2\right)r_3r_4
},
&
\mathcal{M}_{32}^{\uparrow \uparrow}
&=
\frac{
pt_2t_3
}{
-1+qr_2+r_1\left(q+p^2r_2-q^2r_2\right)r_3r_4
},
\\[8pt]
\mathcal{M}_{33}^{\uparrow \uparrow}
&=
r_3+
\frac{
r_1\left(q+p^2r_2-q^2r_2\right)r_4t_3^2
}{
-1+qr_2+r_1\left(q+p^2r_2-q^2r_2\right)r_3r_4
},
&
\mathcal{M}_{34}^{\uparrow \uparrow}
&=
\frac{
r_1\left(q+p^2r_2-q^2r_2\right)t_3t_4
}{
-1+qr_2+r_1\left(q+p^2r_2-q^2r_2\right)r_3r_4
},
\\[8pt]
\mathcal{M}_{41}^{\uparrow \uparrow}
&=
\frac{
\left(q+p^2r_2-q^2r_2\right)r_3t_1t_4
}{
-1+qr_2+r_1\left(q+p^2r_2-q^2r_2\right)r_3r_4
},
&
\mathcal{M}_{42}^{\uparrow \uparrow}
&=
\frac{
pr_3t_2t_4
}{
-1+qr_2+r_1\left(q+p^2r_2-q^2r_2\right)r_3r_4
},
\\[8pt]
\mathcal{M}_{43}^{\uparrow \uparrow}
&=
\frac{
\left(-1+qr_2\right)t_3t_4
}{
1-qr_2-r_1\left(q+p^2r_2-q^2r_2\right)r_3r_4
},
&
\mathcal{M}_{44}^{\uparrow \uparrow}
&=
r_4+
\frac{
r_1\left(q+p^2r_2-q^2r_2\right)r_3t_4^2
}{
-1+qr_2+r_1\left(q+p^2r_2-q^2r_2\right)r_3r_4
},\\[8pt]
\mathcal{M}_{11}^{\downarrow \downarrow} &=
r_1+
\frac{
\left(q+p^2r_2-q^2r_2\right)r_3r_4t_1^2
}{
-1+qr_2+r_1\left(q+p^2r_2-q^2r_2\right)r_3r_4
},
&
\mathcal{M}_{12}^{\downarrow \downarrow}
&=
\frac{
pt_1t_2
}{
-1+qr_2+r_1\left(q+p^2r_2-q^2r_2\right)r_3r_4
},
\\[8pt]
\mathcal{M}_{13}^{\downarrow \downarrow}
&=
\frac{
\left(q+p^2r_2-q^2r_2\right)t_1t_3
}{
-1+qr_2+r_1\left(q+p^2r_2-q^2r_2\right)r_3r_4
},
&
\mathcal{M}_{14}^{\downarrow \downarrow}
&=
\frac{
\left(q+p^2r_2-q^2r_2\right)r_3t_1t_4
}{
-1+qr_2+r_1\left(q+p^2r_2-q^2r_2\right)r_3r_4
},
\\[8pt]
\mathcal{M}_{21}^{\downarrow \downarrow}
&=
\frac{
pr_3r_4t_1t_2
}{
-1+qr_2+r_1\left(q+p^2r_2-q^2r_2\right)r_3r_4
},
&
\mathcal{M}_{22}^{\downarrow \downarrow}
&=
\frac{
1+
\displaystyle\frac{
\left(1-qr_1r_3r_4\right)t_2^2
}{
-1+qr_2+r_1\left(q+p^2r_2-q^2r_2\right)r_3r_4
}
}{
r_2
},
\\[8pt]
\mathcal{M}_{23}^{\downarrow \downarrow}
&=
\frac{
pt_2t_3
}{
-1+qr_2+r_1\left(q+p^2r_2-q^2r_2\right)r_3r_4
},
&
\mathcal{M}_{24}^{\downarrow \downarrow}
&=
\frac{
pr_3t_2t_4
}{
-1+qr_2+r_1\left(q+p^2r_2-q^2r_2\right)r_3r_4
},
\\[8pt]
\mathcal{M}_{31}^{\downarrow \downarrow}
&=
\frac{
\left(-1+qr_2\right)r_4t_1t_3
}{
1-qr_2-r_1\left(q+p^2r_2-q^2r_2\right)r_3r_4
},
&
\mathcal{M}_{32}^{\downarrow \downarrow}
&=
\frac{
pr_1r_4t_2t_3
}{
-1+qr_2+r_1\left(q+p^2r_2-q^2r_2\right)r_3r_4
},
\\[8pt]
\mathcal{M}_{33}^{\downarrow \downarrow}
&=
\frac{
1+
\displaystyle\frac{
\left(-1+qr_2\right)t_3^2
}{
1-qr_2-r_1\left(q+p^2r_2-q^2r_2\right)r_3r_4
}
}{
r_3
},
&
\mathcal{M}_{34}^{\downarrow \downarrow}
&=
\frac{
\left(-1+qr_2\right)t_3t_4
}{
1-qr_2-r_1\left(q+p^2r_2-q^2r_2\right)r_3r_4
},
\\[8pt]
\mathcal{M}_{41}^{\downarrow \downarrow}
&=
\frac{
\left(-1+qr_2\right)t_1t_4
}{
1-qr_2-r_1\left(q+p^2r_2-q^2r_2\right)r_3r_4
},
&
\mathcal{M}_{42}^{\downarrow \downarrow}
&=
\frac{
pr_1t_2t_4
}{
-1+qr_2+r_1\left(q+p^2r_2-q^2r_2\right)r_3r_4
},
\\[8pt]
\mathcal{M}_{43}^{\downarrow \downarrow}
&=
-\frac{
r_1\left(q+p^2r_2-q^2r_2\right)t_3t_4
}{
1-qr_2-r_1\left(q+p^2r_2-q^2r_2\right)r_3r_4
},
&
\mathcal{M}_{44}^{\downarrow \downarrow}
&=
r_4+
\frac{
r_1\left(q+p^2r_2-q^2r_2\right)r_3t_4^2
}{
-1+qr_2+r_1\left(q+p^2r_2-q^2r_2\right)r_3r_4
}.
\end{aligned}
\label{eq:9supp}
\end{equation}

\section{Derivation of quantum shot noise and $\Delta_T$ noise with inelastic scattering}
\label{Sec. II}

We now formulate the noise correlations for the QH and QSH systems after incorporating the effect of the inelastic probe. We begin with the VP configuration, assigning terminal 2 to the floating probe and retaining terminals 1, 3, and 4 as the current probes. In the absence of a temperature bias, all terminals are maintained at the same temperature $T$, and we consider $V_1=V$ and $V_3=V_4=0$. The voltage of the probe, $V_2$, is determined self-consistently by imposing the voltage-probe condition $\langle I_2\rangle=0$.

The current in terminal $i$ can be expressed in the linear response form of the Landauer--Büttiker formalism as $I_i
=
\sum_{j}G_{ij}V_j
+
\Delta I_i,$ where $G_{ij}$ denotes the linear-response conductance relating the current in terminal $i$ to the voltage at terminal $j$, while $\Delta I_i$ represents the intrinsic current fluctuation generated by the scattering region. In contrast to the voltages of the physical terminals, the voltage of the voltage probe is not externally fixed. We therefore decompose the probe voltage as $V_2=\overline{V}_2+\Delta V_2$, where $\overline{V}_2$ is its average value and $\Delta V_2$ represents its fluctuation induced by the stochastic current entering the probe.

The total current in terminal 2 is $
I_2
=
G_{21}V+G_{22}V_2+\Delta I_2,$
where $V_3=V_4=0$ has been used. Taking the ensemble average and using $\langle\Delta I_2\rangle=0$, the voltage-probe condition becomes 
$\langle I_2\rangle
=
G_{21}V+G_{22}\overline{V}_2
=
0.$
Thus, the average voltage developed at the probe is $\overline{V}_2=-G_{21}V/G_{22}$.

Although the average current through the voltage probe vanishes, stochastic current fluctuations generated by the scattering region can produce a nonzero instantaneous current in terminal 2. We define the current fluctuation relative to its ensemble-averaged value as $\delta I_2=I_2-\langle I_2\rangle$. Using $\langle I_2\rangle=0$ and the expression obtained above, we find
$\delta I_2=G_{22}\Delta V_2+\Delta I_2.$
At low frequencies, an ideal voltage probe adjusts its electrochemical potential in response to these fluctuations so that the net current through the probe vanishes at each instant. Thus, imposing the fluctuating voltage-probe condition $\delta I_2=0$, we obtain
$G_{22}\Delta V_2+\Delta I_2=0,
\Delta V_2=-\frac{\Delta I_2}{G_{22}}.$
This relation describes the feedback mechanism of the voltage probe: an intrinsic current fluctuation generated in the scattering region induces a compensating fluctuation of the probe voltage, thereby maintaining the zero-current condition.

The probe-voltage fluctuation also enters the currents recorded at terminals 3 and 4. For terminal $3$, $I_3=G_{31}V+G_{32}V_2+\Delta I_3$. Using the decomposition of the probe voltage, the fluctuation about the average current is therefore $\delta I_3=\Delta I_3+G_{32}\Delta V_2$. Similarly, for terminal $4$, we have $\delta I_4=\Delta I_4+G_{42}\Delta V_2$. Substituting the expression of $\Delta V_2$, the physical current fluctuations at the two measured terminals become
\begin{equation}
\delta I_3
=
\Delta I_3
-
\frac{G_{32}}{G_{22}}\Delta I_2,
\quad
\delta I_4
=
\Delta I_4
-
\frac{G_{42}}{G_{22}}\Delta I_2.
\label{eq:physical_current_fluctuations}
\end{equation}

The measured cross correlation follows from the product of the two probe-corrected current fluctuations, giving. $S_{34}=\langle\delta I_3\delta I_4\rangle$. Using Eq.~\eqref{eq:physical_current_fluctuations}, we obtain
\begin{equation}
\begin{split}
S_{34}
={}&
\left\langle\Delta I_3\Delta I_4\right\rangle
-
\frac{G_{32}}{G_{22}}
\left\langle\Delta I_2\Delta I_4\right\rangle
-
\frac{G_{42}}{G_{22}}
\left\langle\Delta I_3\Delta I_2\right\rangle
+
\frac{G_{32}G_{42}}{G_{22}^{2}}
\left\langle\Delta I_2^2\right\rangle.
\end{split}
\label{eq:S34_expanded}
\end{equation}

The quantity $S_{34}$ in Eq.~\eqref{eq:S34_expanded} contains both thermal and shot-noise contributions. The zero-temperature limit isolates the nonequilibrium partition-noise contribution by eliminating the equilibrium thermal component. Importantly, all the noise correlators appearing on the right-hand side of Eq.~\eqref{eq:S34_expanded} are the coherent ones, before the probe-induced feedback is incorporated.

Let \(S_{ij}^{(0)}\) represent the intrinsic partition-noise correlator of the coherent conductor, before accounting for probe-induced feedback,
defined as $
S_{ij}^{(0)}
\equiv
\left\langle
\Delta I_{i}\Delta I_{j}
\right\rangle_{\mathrm{sh}}.$
Here, the subscript $\mathrm{sh}$ indicates that only the
shot-noise like contribution is retained, with the
equilibrium thermal contribution excluded. At zero temperature, the
thermal contribution vanishes, so that $S_{ij}^{(0)}$ coincides
with the noise correlation of the coherent system. The voltage-probe-induced quantum shot-noise cross-correlation between terminals $3$ and $4$ can then be written as
\begin{equation}
\label{eq:probePM_shot}
\begin{split}
S_{34}
={}&
S_{34}^{(0)}
-
\frac{G_{32}}{G_{22}}S_{24}^{(0)}
-
\frac{G_{42}}{G_{22}}S_{23}^{(0)}
+
\frac{G_{32}G_{42}}{G_{22}^{2}}S_{22}^{(0)}.
\end{split}
\end{equation}

Eq.~\eqref{eq:probePM_shot} makes the role of the coherent correlations particularly transparent. The first term is the coherent correlation between terminals $3$ and $4$, while the second and third terms describe the coupling of the measured currents to the coherent fluctuations involving the voltage probe. The final term accounts for the common probe-voltage fluctuation entering both measured currents. The resulting correlation is therefore constructed from the bare coherent noise correlators and the additional terms generated by the self-consistent probe-voltage response. The coherent noise correlations $S_{ij}^{(0)}$ can be derived directly from Eq. (\ref{eq:1}). This provides a convenient route to incorporate inelastic relaxation while retaining the scattering-theory description of the underlying coherent transport.

We now derive the temperature-driven $\Delta_T$ noise cross correlation in the presence of a Büttiker voltage probe. We consider the same four-terminal configuration, with terminal $2$ acting as the voltage probe and terminals $1$, $3$, and $4$ constituting the physical terminals. We next examine the response to a thermal bias in the absence of an electrical drive. Terminal 1 is hotter relative to the remaining terminals, which are maintained at a common reference temperature, see Table \ref{tab:noise_configurations}.
In contrast to the voltage-temperature probe, the voltage probe is assumed to remain at the temperature $T-\Delta T/2$. Its temperature is therefore externally fixed and is not determined by a heat-current constraint.

We first determine the average voltage developed at the probe under this temperature bias. The average current in terminal 2 is evaluated to linear order in the applied biases and is given as $
\langle I_2\rangle
=
G_{21}V_1+G_{22}\overline{V}_2,$
The voltage-probe condition $\langle I_2\rangle=0$ consequently gives
$G_{21}V_1+G_{22}\overline{V}_2=0.$
For the temperature-driven noise calculation, $V_1=0$, and hence $\overline{V}_2=0.$
Thus, the applied temperature difference does not generate an average voltage at the probe within the present approximation.

The voltage probe nevertheless responds to the intrinsic current fluctuations generated by the temperature-biased scattering region. As in the quantum shot-noise calculation, the fluctuating zero-current condition $\delta I_2=0$ gives
$\Delta V_2=-\frac{\Delta I_2}{G_{22}}.$
Consequently, the current fluctuations measured at terminals $3$ and $4$ retain the same form as in Eq.~\eqref{eq:physical_current_fluctuations}, namely
$\delta I_3
=
\Delta I_3-\frac{G_{32}}{G_{22}}\Delta I_2,
\qquad
\delta I_4
=
\Delta I_4-\frac{G_{42}}{G_{22}}\Delta I_2.$
The current cross correlation measured under the applied temperature bias therefore contains the intrinsic noise correlations of the temperature-biased coherent scattering system, together with the voltage-probe feedback contributions.

We identify \(\Delta_T\) noise with the nonequilibrium partition-noise contribution generated by the thermal bias, evaluated under the zero-average-charge-current condition. We denote the resulting temperature-driven noise correlations of the coherent scattering system, before incorporating the probe-induced voltage feedback, by $\Delta_{T,0}^{ij}$. Therefore, the voltage-probe-induced $\Delta_T$ noise cross correlation between terminals $3$ and $4$ is obtained as
\begin{equation}
\begin{split}
\Delta_T^{34}(\mathrm{VP})
={}&
\Delta_{T,0}^{34}
-\frac{G_{32}}{G_{22}}\Delta_{T,0}^{24}
-\frac{G_{42}}{G_{22}}\Delta_{T,0}^{23}
+\frac{G_{32}G_{42}}{G_{22}^{2}}
\Delta_{T,0}^{22}.
\end{split}
\label{eq:probePM_DT_VP}
\end{equation}

Equation~\eqref{eq:probePM_DT_VP} has exactly the same structure as the voltage-probe expression for the quantum shot-noise cross correlation, with each intrinsic shot-noise correlator replaced by its corresponding temperature-driven $\Delta_T$ noise correlator. The first term represents the intrinsic temperature-driven correlation between terminals $3$ and $4$. The second and third terms describe the correlations involving the voltage-probe fluctuations, while the final term accounts for the common contribution of the probe-voltage fluctuation to both measured currents. Thus, the voltage probe modifies the temperature-driven noise through the same self-consistent charge-current feedback mechanism as in the quantum shot-noise case. However, because the probe temperature remains fixed at the base temperature, no additional thermal feedback associated with a zero-heat-current constraint is present. We next consider the voltage-temperature probe, for which the probe temperature is also determined self-consistently.

We now allow the probe to exchange both charge and energy with the conductor, while requiring its stationary charge and heat currents to vanish, which is precisely the VTP condition. Unlike the VP, the VTP has two self-consistent variables: its electrochemical potential and its temperature. The VTP condition therefore requires both
the average charge current and the average heat current at the probe to
vanish, i.e., $\langle I_2\rangle=0$ and $\langle J_2\rangle=0$.

The stationary probe variables such as voltage and temperature bias follow from the simultaneous vanishing of charge- and heat-currents. Restricting the calculation to linear response and take $V_1=V$, while $V_3=V_4=0$. Under these conditions, the VTP's average charge current depends only on the applied voltage biases. The condition
$\langle I_2\rangle=0$ gives $G_{21}V+G_{22} \bar{V_2}=0,
\bar{V_2}=-\frac{G_{21}}{G_{22}}V.$ Thus, in the presence of a finite voltage bias, the voltage probe
develops a voltage determined by the conductance ratios. 

To isolate the $\Delta_T$ noise, we set all externally applied voltages to zero and introduce the temperature bias through the reservoir temperatures. Consequently, $V_1=V_3=V_4=0$ immediately implies $V_2=0$. The temperature bias is
introduced by taking $T_1=T+\Delta T/2$ and
$T_3=T_4=T-\Delta T/2$, while the probe temperature is written as
$T_2=T+\delta T_2$, where $\delta T_2$ is determined by the heat-current
constraint.

To linear order in the temperature biases, the probe heat current is governed by the thermal-conductance matrix elements $K_{ij}$. With
the above temperature assignments, the condition
$\langle J_2\rangle=0$ becomes
\begin{equation}
K_{21}\frac{\Delta T}{2}
+
K_{22}\delta T_2
-
K_{23}\frac{\Delta T}{2}
-
K_{24}\frac{\Delta T}{2}
=0.
\label{eq:J2_VTP}
\end{equation}
Here, $K_{ij}$ denotes the thermal conductance relating the
heat current in terminal $i$ to the temperature variation at
terminal $j$. Solving Eq.~\eqref{eq:J2_VTP} for the temperature
shift of the probe gives
\begin{equation}
\delta T_2
=
\frac{
-K_{21}\dfrac{\Delta T}{2}
+K_{23}\dfrac{\Delta T}{2}
+K_{24}\dfrac{\Delta T}{2}
}{K_{22}}.
\label{eq:T2_VTP}
\end{equation}
Equivalently, for the temperature bias used in our calculations,
$\Delta T=0.1T$, the probe temperature is
$T_2=T+\delta T_2$, with $\delta T_2$ determined by
Eq.~\eqref{eq:T2_VTP}. Thus, the VTP condition fixes the probe
temperature such that no net heat current flows into terminal $2$.

The determination of $T_2$ is essential for evaluating the
temperature-driven noise. The corresponding quantum noise correlation calculated with a
finite temperature bias contains both the equilibrium thermal
contribution and the temperature-bias-induced contribution, which is nothing but the shot noise-like contribution. Since the average charge currents in terminals
$3$ and $4$ is required to vanish, we impose
$\langle I_3\rangle = \langle I_4\rangle=0$. In the present configuration,
this condition is satisfied for $V=0$, which also ensures $V_2=0$.

The fluctuation of the VTP must, in addition, preserve the
zero-current and zero-heat-current constraints. Following the same
linear response approach used for the voltage probe, the resulting
current fluctuations at terminals $3$ and $4$ acquire corrections due
to the fluctuating probe variables. Consequently, the relation
between the coherent and probe-induced $\Delta_T$ noise correlations
has exactly the same form as that obtained for the quantum shot noise.

We denote the $\Delta_T$ noise cross correlations of the coherent
scattering system, before incorporating the probe-induced corrections
$\Delta_{T,0}^{ij}$. The corresponding $\Delta_T$ noise
cross correlation in the presence of the voltage probe is therefore
\begin{equation}
\begin{split}
\Delta_T^{34}
={}&
\Delta_{T,0}^{34}
-\frac{G_{32}}{G_{22}}\Delta_{T,0}^{24}
-\frac{G_{42}}{G_{22}}\Delta_{T,0}^{23}
+\frac{G_{32}G_{42}}{G_{22}^{2}}
\Delta_{T,0}^{22}.
\end{split}
\label{eq:probePM_DT}
\end{equation}

Equation~\eqref{eq:probePM_DT} has the same structure as the
voltage-probe expression for the quantum shot noise, with each
coherent shot-noise correlator $S_{ij}^{(0)}$ replaced by the
corresponding coherent $\Delta_T$ noise correlator
$\Delta_{T,0}^{ij}$. Thus, the effect of the inelastic probe on
$\Delta_T$ noise is again generated through the self-consistent
feedback of the probe, while the quantities entering the right-hand
side are evaluated from the underlying coherent scattering problem.

The first term in Eq.~\eqref{eq:probePM_DT} represents the intrinsic
$\Delta_T$ correlation between terminals $3$ and $4$. The second and
third terms account for the correlations of the probe fluctuations
with the currents at the two measured terminals, while the final term
describes the common contribution of the probe fluctuations to both
measured currents. Hence, the same coherent-to-incoherent mapping that
relates the quantum shot noise in the presence of a voltage probe to
the corresponding coherent noise also governs the temperature-driven
noise, with the temperature dependence entering through the
self-consistent VTP temperature $T_2$.

For the disordered QSH setup, the derivation proceeds in exactly the same manner as for the QH system, with the additional spin degree of freedom explicitly retained in the scattering matrix. The voltage-probe conditions and the corresponding self-consistent fluctuations of the probe voltage are therefore identical in form to those obtained above. The difference is that the charge-current fluctuations contain contributions from both spin sectors. Accordingly, the quantum shot-noise cross correlation is obtained by summing the spin-resolved correlations, such that \(S_{ij}=S_{ij}^{\uparrow\uparrow}+S_{ij}^{\downarrow\downarrow}\). Consequently, the expression for the probe-induced \(S_{34}\) retains precisely the same structure as in the QH case, with every noise correlator understood as the sum of its spin-up and spin-down contributions. In particular, for phase and momentum relaxation, the QSH result is obtained from Eq.~\eqref{eq:probePM_shot} by replacing each coherent correlator \(S_{ij}^{(0)}\) by \(S_{ij}^{\uparrow\uparrow(0)}+S_{ij}^{\downarrow\downarrow(0)}\). Thus, the inelastic probe modifies the QSH correlations through the same self-consistent voltage-feedback mechanism, while the helical nature of the edge modes is encoded in the spin-resolved scattering amplitudes.

The same reasoning applies to the temperature-driven noise. The \(\Delta_T\) noise cross correlation in the QSH system is the sum of the corresponding spin-resolved contributions, \(\Delta_T^{ij}=\Delta_T^{ij,\uparrow\uparrow}+\Delta_T^{ij,\downarrow\downarrow}\). Therefore, the probe-induced \(\Delta_T^{34}\) has exactly the same algebraic structure as the QH result, with each coherent \(\Delta_T\) noise correlator replaced by the sum of its spin-up and spin-down coherent contributions. For phase relaxation, the corresponding expression is consequently obtained from Eq.~\eqref{eq:probePM_DT} through the replacement \(\Delta_{T,0}^{ij}\rightarrow\Delta_{T,0}^{ij,\uparrow\uparrow}+\Delta_{T,0}^{ij,\downarrow\downarrow}\). Hence, the distinction between QH and QSH systems does not alter the probe-induced feedback structure of the noise; rather, it enters through the spin-resolved scattering correlations that constitute the total QSH noise.

\section{Analytical expressions of quantum shot noise and $\Delta_T$ noise}
\label{Sec. III}
\subsection{Zero-temperature quantum shot noise with voltage probe in QH and QSH setup}

We begin by obtaining a closed analytical form for the zero-temperature cross correlation in the presence of the inelastic probe. Terminal $2$ is treated as a voltage probe, while terminals $1$, $3$, and $4$ constitute the current terminals. We consider a finite voltage bias with $V_1=V$ and $V_3=V_4=0$, while the probe voltage $V_2$ is determined self-consistently from the condition $\langle I_2\rangle=0$. For the electrical-bias configuration, the reservoirs share a common temperature and taking the zero-temperature limit removes the equilibrium thermal contribution.

Within scattering theory, the zero-frequency correlator between contacts \(i\) and \(j\) is expressed in terms of the corresponding scattering amplitudes and reservoir distributions as in Eq. (\ref{eq:1}) is,
\begin{equation}
\begin{split}
Q_{ij}
={}&
G_0\sum_{\gamma,\delta}\int dE\,
\mathcal{A}_{\gamma\delta}^{(i)}(E)
\mathcal{A}_{\delta\gamma}^{(j)}(E)
\left[
f_\gamma(E)\bigl(1-f_\delta(E)\bigr)
+
\bigl(1-f_\gamma(E)\bigr)f_\delta(E)
\right],
\end{split}
\end{equation}
where
$\mathcal{A}_{\gamma\delta}^{(i)}
=\delta_{i\gamma}\delta_{i\delta}
-\mathcal{M}_{i\gamma}^{\dagger}\mathcal{M}_{i\delta}$
and $G_0=2e^2/h$. Here, $\mathcal{M}_{i\gamma}$ denotes the scattering amplitude from an incoming state in terminal $\gamma$ to an outgoing state in terminal $i$.

At zero temperature, the Fermi--Dirac distribution reduces to
$f_i(E)=\Theta(eV_i-E)$. Consequently,
\begin{equation}
f_\gamma(1-f_\delta)+(1-f_\gamma)f_\delta
=
\begin{cases}
1, & \min(eV_\gamma,eV_\delta)<E<
\max(eV_\gamma,eV_\delta),\\
0, & \text{otherwise}.
\end{cases}
\end{equation}
It follows directly that
\begin{equation}
\label{eq:zeroT_fermi_integral}
\int dE\,
\left[
f_\gamma(1-f_\delta)
+(1-f_\gamma)f_\delta
\right]
=e|V_\gamma-V_\delta|.
\end{equation}

For an energy-independent scattering matrix within the bias window, the scattering amplitudes can be taken outside the energy integration. For distinct current terminals $i\neq j$ and distinct reservoir indices $\gamma\neq\delta$, we have
\begin{equation}
\begin{split}
\mathcal{A}_{\gamma\delta}^{(i)}
\mathcal{A}_{\delta\gamma}^{(j)}
&=
\mathcal{M}_{i\gamma}^{*}\mathcal{M}_{i\delta}
\mathcal{M}_{j\delta}^{*}\mathcal{M}_{j\gamma}.
\end{split}
\end{equation}
Combining the contributions from the two ordered pairs $(\gamma,\delta)$ and $(\delta,\gamma)$ gives the real scattering coefficient
\begin{equation}
\label{eq:C_alpha_beta}
\mathcal{C}_{ij}^{\gamma\delta}
=
2\,\mathrm{Re}
\left[
\mathcal{M}_{i\gamma}
\mathcal{M}_{j\delta}
\mathcal{M}_{i\delta}^{*}
\mathcal{M}_{j\gamma}^{*}
\right].
\end{equation}
For identical current indices, this reduces to
\begin{equation}
\mathcal{C}_{ii}^{\gamma\delta}
=
2\left|\mathcal{M}_{i\gamma}\right|^2
\left|\mathcal{M}_{i\delta}\right|^2.
\end{equation}
The terms with $\gamma=\delta$ do not contribute in the zero-temperature limit, since $f_\gamma(1-f_\gamma)=0$. The resulting coherent correlator is therefore organized as a sum of contributions from distinct reservoir pairs and they are given as:
\begin{equation}
\label{eq:general_zeroT_shot}
S_{ij}^{(0)}
=
G_0e\sum_{\gamma<\delta}
\mathcal{C}_{ij}^{\gamma\delta}
|V_\gamma-V_\delta|.
\end{equation}

For the voltage configuration considered here, $V_1=V$ and $V_3=V_4=0$, the probe voltage is determined by the condition
\begin{equation}
\langle I_2\rangle
=
G_{21}V_1+G_{22}V_2
+G_{23}V_3+G_{24}V_4=0.
\end{equation}
Using $V_3=V_4=0$, we obtain
\begin{equation}
\label{eq:V2_probe}
V_2=-\frac{G_{21}}{G_{22}}V
\equiv\eta V,
\qquad
\eta=-\frac{G_{21}}{G_{22}}.
\end{equation}
For $0\leq\eta\leq1$, the nonzero voltage differences are
$|V_1-V_2|=(1-\eta)V$,
$|V_1-V_3|=|V_1-V_4|=V$, and
$|V_2-V_3|=|V_2-V_4|=\eta V$.
Substituting these voltage differences into Eq.~\eqref{eq:general_zeroT_shot}, the coherent shot-noise correlation becomes
\begin{equation}
\label{eq:coherent_shot_expanded}
\begin{split}
S_{ij}^{(0)}
=G_0eV\Big[
&(1-\eta)\mathcal{C}_{ij}^{12}
+\mathcal{C}_{ij}^{13}
+\mathcal{C}_{ij}^{14}+\eta\big(
\mathcal{C}_{ij}^{23}
+\mathcal{C}_{ij}^{24}
\big)
\Big].
\end{split}
\end{equation}
For the present configuration, $V_3=V_4=0$, and hence the contribution involving the pair $(3,4)$ vanishes. The coherent correlation between terminals $3$ and $4$ therefore becomes,

\begin{equation}
\label{eq:S34_0_analytical}
\begin{split}
S_{34}^{(0)}
={}&
G_0 e\Big[
\mathcal{C}_{34}^{12}|V-V_2|
+\mathcal{C}_{34}^{13}|V|
+\mathcal{C}_{34}^{14}|V|
+\mathcal{C}_{34}^{23}|V_2|
+\mathcal{C}_{34}^{24}|V_2|
\Big].
\end{split}
\end{equation}

Similarly, the coherent correlations involving the voltage probe and the other terminals are:

\begin{equation}
\label{eq:S24_0_analytical}
\begin{split}
S_{24}^{(0)}
={}&
G_0 e\Big[
\mathcal{C}_{24}^{12} |V-V_2|
+\mathcal{C}_{24}^{13}|V|
+\mathcal{C}_{24}^{14}|V|
+\mathcal{C}_{24}^{23} |V_2|
+\mathcal{C}_{24}^{24} |V_2|
\Big],\\
S_{23}^{(0)}
={}&
G_0 e\Big[
\mathcal{C}_{23}^{12}|V-V_2|
+\mathcal{C}_{23}^{13}|V|
+\mathcal{C}_{23}^{14}|V|
+\mathcal{C}_{23}^{23}|V_2|
+\mathcal{C}_{23}^{24}|V_2|
\Big],\\
S_{22}^{(0)}
={}&
G_0 e\Big[
\mathcal{C}_{22}^{12}|V-V_2|
+\mathcal{C}_{22}^{13}|V|
+\mathcal{C}_{22}^{14}|V|
+\mathcal{C}_{22}^{23}|V_2|
+\mathcal{C}_{22}^{24}|V_2|
\Big].
\end{split}
\end{equation}

The voltage of the voltage probe is obtained from the vanishing average charge current, $\langle I_2\rangle=0$. For the present voltage configuration, this condition gives $G_{21}V+G_{22}V_2=0$. Using $G_{21}=-\mathcal{T}_{21}$ and $G_{22}=1-\mathcal{T}_{22}$, the probe voltage is therefore $
\label{eq:V2_zeroT_shot}
V_2
=
-\frac{G_{21}}{G_{22}}V
=
\frac{\mathcal{T}_{21}}{1-\mathcal{T}_{22}}V.$ Introducing $\eta=-G_{21}/G_{22}$, so that $V_2=\eta V$, the coherent noise correlations can be written in a form explicitly proportional to the applied voltage,

\begin{equation}
\label{eq:general_zeroT_shot_eta}
\begin{split}
S_{ij}^{(0)}
={}&
G_0 eV \Big[
\mathcal{C}_{ij}^{12}|1-\eta|
+\mathcal{C}_{ij}^{13}
+\mathcal{C}_{ij}^{14}
+|\eta|\left(
\mathcal{C}_{ij}^{23}
+\mathcal{C}_{ij}^{24}
\right)
\Big].
\end{split}
\end{equation}

Here, $0 \leq \eta \leq 1$, so the terms like $1-\eta$ are always positive; therefore, we write the terms such as $|1-\eta|$ and $|\eta|$ as only $(1-\eta)$ and $\eta$, respectively. The final noise measured between terminals $3$ and $4$ is obtained by incorporating the fluctuations of the voltage probe. The voltage-probe constraint results in

\begin{equation}
\label{eq:probePM_shot_analytical}
\begin{split}
S_{34}
={}&
S_{34}^{(0)}
-\frac{G_{32}}{G_{22}}S_{24}^{(0)}
-\frac{G_{42}}{G_{22}}S_{23}^{(0)}
+\frac{G_{32}G_{42}}{G_{22}^{2}}S_{22}^{(0)}.
\end{split}
\end{equation}

which finally gives rise to

\begin{equation}
\label{eq:final_S34_PM}
\begin{split}
S_{34}
={}&G_0 eV\Bigg\{
(1-\eta)\mathcal{C}_{34}^{12}
+\mathcal{C}_{34}^{13}
+\mathcal{C}_{34}^{14}
+\eta\left(
\mathcal{C}_{34}^{23}
+\mathcal{C}_{34}^{24}
\right)
-\frac{G_{32}}{G_{22}}
\Bigg[
(1-\eta)\mathcal{C}_{24}^{12}
+\mathcal{C}_{24}^{13}
+\mathcal{C}_{24}^{14}
+\eta\left(
\mathcal{C}_{24}^{23}
+\mathcal{C}_{24}^{24}
\right)
\Bigg]
\\
&-\frac{G_{42}}{G_{22}}
\Bigg[
(1-\eta)\mathcal{C}_{23}^{12}
+\mathcal{C}_{23}^{13}
+\mathcal{C}_{23}^{14}
+\eta\left(
\mathcal{C}_{23}^{23}
+\mathcal{C}_{23}^{24}
\right)
\Bigg]
+\frac{G_{32}G_{42}}{G_{22}^{2}}
\Bigg[
(1-\eta)\mathcal{C}_{22}^{12}
+\mathcal{C}_{22}^{13}
+\mathcal{C}_{22}^{14}
+\eta\left(
\mathcal{C}_{22}^{23}
+\mathcal{C}_{22}^{24}
\right)
\Bigg]
\Bigg\}.
\end{split}
\end{equation}

where, the scattering coefficients entering the expression for $S_{34}$ are
\begin{equation}
\begin{aligned}
\mathcal{C}_{34}^{12}
&=
2\,\mathrm{Re}
\left[
\mathcal{M}_{31}\mathcal{M}_{42}\mathcal{M}_{32}^{*}\mathcal{M}_{41}^{*}
\right],
&
\mathcal{C}_{34}^{13}
&=
2\,\mathrm{Re}
\left[
\mathcal{M}_{31}\mathcal{M}_{43}\mathcal{M}_{33}^{*}\mathcal{M}_{41}^{*}
\right],
\\
\mathcal{C}_{34}^{14}
&=
2\,\mathrm{Re}
\left[
\mathcal{M}_{31}\mathcal{M}_{44}\mathcal{M}_{34}^{*}\mathcal{M}_{41}^{*}
\right],
&
\mathcal{C}_{34}^{23}
&=
2\,\mathrm{Re}
\left[
\mathcal{M}_{32}\mathcal{M}_{43}\mathcal{M}_{33}^{*}\mathcal{M}_{42}^{*}
\right],
\\
\mathcal{C}_{34}^{24}
&=
2\,\mathrm{Re}
\left[
\mathcal{M}_{32}\mathcal{M}_{44}\mathcal{M}_{34}^{*}\mathcal{M}_{42}^{*}
\right],
&
\mathcal{C}_{24}^{12}
&=
2\,\mathrm{Re}
\left[
\mathcal{M}_{21}\mathcal{M}_{42}\mathcal{M}_{22}^{*}\mathcal{M}_{41}^{*}
\right],
\\
\mathcal{C}_{24}^{13}
&=
2\,\mathrm{Re}
\left[
\mathcal{M}_{21}\mathcal{M}_{43}\mathcal{M}_{23}^{*}\mathcal{M}_{41}^{*}
\right],
&
\mathcal{C}_{24}^{14}
&=
2\,\mathrm{Re}
\left[
\mathcal{M}_{21}\mathcal{M}_{44}\mathcal{M}_{24}^{*}\mathcal{M}_{41}^{*}
\right],
\\
\mathcal{C}_{24}^{23}
&=
2\,\mathrm{Re}
\left[
\mathcal{M}_{22}\mathcal{M}_{43}\mathcal{M}_{23}^{*}\mathcal{M}_{42}^{*}
\right],
&
\mathcal{C}_{24}^{24}
&=
2\,\mathrm{Re}
\left[
\mathcal{M}_{22}\mathcal{M}_{44}\mathcal{M}_{24}^{*}\mathcal{M}_{42}^{*}
\right],
\\
\mathcal{C}_{23}^{12}
&=
2\,\mathrm{Re}
\left[
\mathcal{M}_{21}\mathcal{M}_{32}\mathcal{M}_{22}^{*}\mathcal{M}_{31}^{*}
\right],
&
\mathcal{C}_{23}^{13}
&=
2\,\mathrm{Re}
\left[
\mathcal{M}_{21}\mathcal{M}_{33}\mathcal{M}_{23}^{*}\mathcal{M}_{31}^{*}
\right],
\\
\mathcal{C}_{23}^{14}
&=
2\,\mathrm{Re}
\left[
\mathcal{M}_{21}\mathcal{M}_{34}\mathcal{M}_{24}^{*}\mathcal{M}_{31}^{*}
\right],
&
\mathcal{C}_{23}^{23}
&=
2\,\mathrm{Re}
\left[
\mathcal{M}_{22}\mathcal{M}_{33}\mathcal{M}_{23}^{*}\mathcal{M}_{32}^{*}
\right],
\\
\mathcal{C}_{23}^{24}
&=
2\,\mathrm{Re}
\left[
\mathcal{M}_{22}\mathcal{M}_{34}\mathcal{M}_{24}^{*}\mathcal{M}_{32}^{*}
\right],
&
\mathcal{C}_{22}^{12}
&=
2\,\mathrm{Re}
\left[
\mathcal{M}_{21}\mathcal{M}_{22}\mathcal{M}_{21}^{*}\mathcal{M}_{22}^{*}
\right],
\\
\mathcal{C}_{22}^{13}
&=
2\,\mathrm{Re}
\left[
\mathcal{M}_{21}\mathcal{M}_{23}\mathcal{M}_{21}^{*}\mathcal{M}_{23}^{*}
\right],
&
\mathcal{C}_{22}^{14}
&=
2\,\mathrm{Re}
\left[
\mathcal{M}_{21}\mathcal{M}_{24}\mathcal{M}_{21}^{*}\mathcal{M}_{24}^{*}
\right],
\\
\mathcal{C}_{22}^{23}
&=
2\,\mathrm{Re}
\left[
\mathcal{M}_{22}\mathcal{M}_{23}\mathcal{M}_{22}^{*}\mathcal{M}_{23}^{*}
\right],
&
\mathcal{C}_{22}^{24}
&=
2\,\mathrm{Re}
\left[
\mathcal{M}_{22}\mathcal{M}_{24}\mathcal{M}_{22}^{*}\mathcal{M}_{24}^{*}
\right].
\end{aligned}
\label{eq:C_coefficients_PM}
\end{equation}

Here $S_{ij}^{(0)}$ denotes the intrinsic zero-temperature shot-noise correlation calculated from the scattering matrix before incorporating the probe-induced voltage feedback. Thus, the right-hand side of Eq.~\eqref{eq:probePM_shot_analytical} contains only intrinsic shot-noise correlations. The inelastic contribution to the measured noise arises from their combination with the self-consistent fluctuation of the voltage probe. In terms of the transmission probabilities, $G_{32}=-T_{32}$ and $G_{42}=-T_{42}$, while $G_{22}=1-T_{22}$. The probe-mediated redistribution of current fluctuations is governed by the conductance ratios that determine how fluctuations generated at the probe are transferred to terminals $3$ and $4$.

Substituting the analytical expressions for the bare correlations into Eq.~\eqref{eq:probePM_shot_analytical}, we obtain Eq.~\eqref{eq:final_S34_PM}. To express this result more compactly, we first define the reservoir-pair weights
\begin{equation}
w_{\gamma\delta}=
\begin{cases}
1-\eta, & (\gamma,\delta)=(1,2),\\
1, & (\gamma,\delta)=(1,3),(1,4),\\
\eta, & (\gamma,\delta)=(2,3),(2,4).
\end{cases}
\label{eq:reservoir_pair_weights}
\end{equation}
Using these weights, Eq.~\eqref{eq:final_S34_PM} can be rewritten as
\begin{equation}
\begin{split}
S_{34}=G_0eV\sum_{\gamma<\delta}
w_{\gamma\delta}\Bigg[
&\mathcal C_{34}^{\gamma\delta}
-\frac{G_{32}}{G_{22}}\mathcal C_{24}^{\gamma\delta}
-\frac{G_{42}}{G_{22}}\mathcal C_{23}^{\gamma\delta}+\frac{G_{32}G_{42}}{G_{22}^{2}}
\mathcal C_{22}^{\gamma\delta}
\Bigg].
\end{split}
\label{eq:S34_grouped}
\end{equation}
Each reservoir-pair contribution is modified by an identical feedback operation, allowing the probe correction to be incorporated at the level of individual pairs. We therefore introduce the probe-induced reservoir-pair coefficients
\begin{equation}
\begin{split}
\widetilde{\mathcal C}_{34}^{\gamma\delta}
={}&\mathcal C_{34}^{\gamma\delta}
-\frac{G_{32}}{G_{22}}\mathcal C_{24}^{\gamma\delta}
-\frac{G_{42}}{G_{22}}\mathcal C_{23}^{\gamma\delta}+\frac{G_{32}G_{42}}{G_{22}^{2}}
\mathcal C_{22}^{\gamma\delta}.
\end{split}
\label{eq:EM_Ctilde}
\end{equation}
Substituting Eq.~\eqref{eq:EM_Ctilde} into Eq.~\eqref{eq:S34_grouped}, we arrive at $
S_{34}=G_0eV
\sum_{\gamma<\delta}
w_{\gamma\delta}
\widetilde{\mathcal C}_{34}^{\gamma\delta}.$
Finally, using the explicit weights in Eq.~\eqref{eq:reservoir_pair_weights}, the shot-noise cross correlation takes the compact form
\begin{equation}
\begin{split}
S_{34}=G_0eV\Big[
&(1-\eta)\widetilde{\mathcal C}_{34}^{12}
+\widetilde{\mathcal C}_{34}^{13}
+\widetilde{\mathcal C}_{34}^{14}+\eta\left(
\widetilde{\mathcal C}_{34}^{23}
+\widetilde{\mathcal C}_{34}^{24}
\right)
\Big].
\end{split}
\label{eq:EM_shot_compact}
\end{equation}

Equations~\eqref{eq:final_S34_PM} together with Eq.~\eqref{eq:EM_shot_compact}, provide the analytical zero-temperature shot-noise correlations entering Eq.~\eqref{eq:probePM_shot_analytical}. Thus, the energy integrals appearing in the numerical evaluation reduce to finite bias-window contributions, while the dependence on the scattering region is completely contained in the coefficients $\mathcal{C}_{ij}^{\gamma\delta}$.

For the quantum spin Hall (QSH) system, the derivation follows exactly the same procedure as for the quantum Hall (QH) case. The presence of the two counterpropagating spin channels does not modify the structure of the voltage-probe constraint or the resulting probe-induced feedback terms. Instead, the intrinsic current correlations and conductances entering the voltage-probe expression acquire contributions from both spin channels. In particular, the spin-resolved noise correlation is characterized by the coefficient $\mathcal{C}_{ij}^{\gamma\delta;\sigma\sigma}
=
2\,\mathrm{Re}
\left[
\mathcal{M}_{i\gamma}^{\sigma\sigma}
\mathcal{M}_{j\delta}^{\sigma\sigma}
\mathcal{M}_{i\delta}^{\sigma\sigma *}
\mathcal{M}_{j\gamma}^{\sigma\sigma *}
\right],$ where $\sigma=\uparrow,\downarrow$ denotes the spin channel. The corresponding coefficient entering the total QSH noise is obtained by summing over the two spin channels, i.e.,
$\mathcal{C}_{ij}^{\gamma\delta}
=
\mathcal{C}_{ij}^{\gamma\delta;\uparrow\uparrow}
+
\mathcal{C}_{ij}^{\gamma\delta;\downarrow\downarrow}$.
Similarly, the conductance $G_{ij}$ appearing in the QSH expression denotes the total conductance obtained by summing the contributions from the two spin channels. Similarly, the conductances entering the voltage-probe correction are the total conductances obtained by summing over the two spin channels. In particular, we define $G_{21}=\sum_{\sigma\in{\uparrow,\downarrow}}G_{21;\sigma\sigma}$ and $G_{22}=\sum_{\sigma\in{\uparrow,\downarrow}}G_{22;\sigma\sigma}$. The average voltage of the voltage probe is therefore defined via the dimensionless parameter $\eta=-G_{21}/G_{22}$, such that $V_2=\eta V$.

Applying the zero-temperature bias-window integration together with the terminal-2 probe condition gives, the zero-temperature quantum shot-noise cross correlation for the QSH system with simultaneous phase and momentum relaxation takes the same form as that obtained for the QH system,
\begin{equation}
\label{eq:final_S34_PM_QSH}
\begin{split}
S_{34}
={}&G_0 eV\Bigg\{
(1-\eta)\mathcal{C}_{34}^{12}
+\mathcal{C}_{34}^{13}
+\mathcal{C}_{34}^{14}
+\eta\left(
\mathcal{C}_{34}^{23}
+\mathcal{C}_{34}^{24}
\right)
-\frac{G_{32}}{G_{22}}
\Bigg[
(1-\eta)\mathcal{C}_{24}^{12}
+\mathcal{C}_{24}^{13}
+\mathcal{C}_{24}^{14}
+\eta\left(
\mathcal{C}_{24}^{23}
+\mathcal{C}_{24}^{24}
\right)
\Bigg]
\\
&-\frac{G_{42}}{G_{22}}
\Bigg[
(1-\eta)\mathcal{C}_{23}^{12}
+\mathcal{C}_{23}^{13}
+\mathcal{C}_{23}^{14}
+\eta\left(
\mathcal{C}_{23}^{23}
+\mathcal{C}_{23}^{24}
\right)
\Bigg]
+\frac{G_{32}G_{42}}{G_{22}^{2}}
\Bigg[
(1-\eta)\mathcal{C}_{22}^{12}
+\mathcal{C}_{22}^{13}
+\mathcal{C}_{22}^{14}
+\eta\left(
\mathcal{C}_{22}^{23}
+\mathcal{C}_{22}^{24}
\right)
\Bigg]
\Bigg\}.
\end{split}
\end{equation}

Here, every coefficient $\mathcal{C}_{ij}^{\gamma\delta}$ in Eq.~\eqref{eq:final_S34_PM_QSH} represents the sum of the corresponding spin-resolved contributions, $
\mathcal{C}_{ij}^{\gamma\delta}
=
\mathcal{C}_{ij}^{\gamma\delta;\uparrow\uparrow}
+
\mathcal{C}_{ij}^{\gamma\delta;\downarrow\downarrow}.$
Thus, for example, $\mathcal{C}_{34}^{12}$ denotes the combined correlation generated by the spin-up and spin-down edge channels. The same spin summation is understood for the conductances, so that the ratios $G_{32}/G_{22}$ and $G_{42}/G_{22}$ describe the response of the total QSH current to fluctuations of the voltage probe.

For the QSH system, the scattering coefficients entering the expression
for $S_{34}$ are obtained by summing the contributions from the
$\uparrow$ and $\downarrow$ spin channels. Explicitly,
\begin{equation}
\begin{aligned}
\mathcal{C}_{34}^{12}
&=
2\,\mathrm{Re}
\left[
\mathcal{M}_{31}^{\uparrow\uparrow}
\mathcal{M}_{42}^{\uparrow\uparrow}
\mathcal{M}_{32}^{\uparrow\uparrow *}
\mathcal{M}_{41}^{\uparrow\uparrow *}
\right]
+
2\,\mathrm{Re}
\left[
\mathcal{M}_{31}^{\downarrow\downarrow}
\mathcal{M}_{42}^{\downarrow\downarrow}
\mathcal{M}_{32}^{\downarrow\downarrow *}
\mathcal{M}_{41}^{\downarrow\downarrow *}
\right],
\\
\mathcal{C}_{34}^{13}
&=
2\,\mathrm{Re}
\left[
\mathcal{M}_{31}^{\uparrow\uparrow}
\mathcal{M}_{43}^{\uparrow\uparrow}
\mathcal{M}_{33}^{\uparrow\uparrow *}
\mathcal{M}_{41}^{\uparrow\uparrow *}
\right]
+
2\,\mathrm{Re}
\left[
\mathcal{M}_{31}^{\downarrow\downarrow}
\mathcal{M}_{43}^{\downarrow\downarrow}
\mathcal{M}_{33}^{\downarrow\downarrow *}
\mathcal{M}_{41}^{\downarrow\downarrow *}
\right],
\\
\mathcal{C}_{34}^{14}
&=
2\,\mathrm{Re}
\left[
\mathcal{M}_{31}^{\uparrow\uparrow}
\mathcal{M}_{44}^{\uparrow\uparrow}
\mathcal{M}_{34}^{\uparrow\uparrow *}
\mathcal{M}_{41}^{\uparrow\uparrow *}
\right]
+
2\,\mathrm{Re}
\left[
\mathcal{M}_{31}^{\downarrow\downarrow}
\mathcal{M}_{44}^{\downarrow\downarrow}
\mathcal{M}_{34}^{\downarrow\downarrow *}
\mathcal{M}_{41}^{\downarrow\downarrow *}
\right],
\\
\mathcal{C}_{34}^{23}
&=
2\,\mathrm{Re}
\left[
\mathcal{M}_{32}^{\uparrow\uparrow}
\mathcal{M}_{43}^{\uparrow\uparrow}
\mathcal{M}_{33}^{\uparrow\uparrow *}
\mathcal{M}_{42}^{\uparrow\uparrow *}
\right]
+
2\,\mathrm{Re}
\left[
\mathcal{M}_{32}^{\downarrow\downarrow}
\mathcal{M}_{43}^{\downarrow\downarrow}
\mathcal{M}_{33}^{\downarrow\downarrow *}
\mathcal{M}_{42}^{\downarrow\downarrow *}
\right],
\\
\mathcal{C}_{34}^{24}
&=
2\,\mathrm{Re}
\left[
\mathcal{M}_{32}^{\uparrow\uparrow}
\mathcal{M}_{44}^{\uparrow\uparrow}
\mathcal{M}_{34}^{\uparrow\uparrow *}
\mathcal{M}_{42}^{\uparrow\uparrow *}
\right]
+
2\,\mathrm{Re}
\left[
\mathcal{M}_{32}^{\downarrow\downarrow}
\mathcal{M}_{44}^{\downarrow\downarrow}
\mathcal{M}_{34}^{\downarrow\downarrow *}
\mathcal{M}_{42}^{\downarrow\downarrow *}
\right],
\\[2mm]
\mathcal{C}_{24}^{12}
&=
2\,\mathrm{Re}
\left[
\mathcal{M}_{21}^{\uparrow\uparrow}
\mathcal{M}_{42}^{\uparrow\uparrow}
\mathcal{M}_{22}^{\uparrow\uparrow *}
\mathcal{M}_{41}^{\uparrow\uparrow *}
\right]
+
2\,\mathrm{Re}
\left[
\mathcal{M}_{21}^{\downarrow\downarrow}
\mathcal{M}_{42}^{\downarrow\downarrow}
\mathcal{M}_{22}^{\downarrow\downarrow *}
\mathcal{M}_{41}^{\downarrow\downarrow *}
\right],
\\
\mathcal{C}_{24}^{13}
&=
2\,\mathrm{Re}
\left[
\mathcal{M}_{21}^{\uparrow\uparrow}
\mathcal{M}_{43}^{\uparrow\uparrow}
\mathcal{M}_{23}^{\uparrow\uparrow *}
\mathcal{M}_{41}^{\uparrow\uparrow *}
\right]
+
2\,\mathrm{Re}
\left[
\mathcal{M}_{21}^{\downarrow\downarrow}
\mathcal{M}_{43}^{\downarrow\downarrow}
\mathcal{M}_{23}^{\downarrow\downarrow *}
\mathcal{M}_{41}^{\downarrow\downarrow *}
\right],
\\
\mathcal{C}_{24}^{14}
&=
2\,\mathrm{Re}
\left[
\mathcal{M}_{21}^{\uparrow\uparrow}
\mathcal{M}_{44}^{\uparrow\uparrow}
\mathcal{M}_{24}^{\uparrow\uparrow *}
\mathcal{M}_{41}^{\uparrow\uparrow *}
\right]
+
2\,\mathrm{Re}
\left[
\mathcal{M}_{21}^{\downarrow\downarrow}
\mathcal{M}_{44}^{\downarrow\downarrow}
\mathcal{M}_{24}^{\downarrow\downarrow *}
\mathcal{M}_{41}^{\downarrow\downarrow *}
\right],
\\
\mathcal{C}_{24}^{23}
&=
2\,\mathrm{Re}
\left[
\mathcal{M}_{22}^{\uparrow\uparrow}
\mathcal{M}_{43}^{\uparrow\uparrow}
\mathcal{M}_{23}^{\uparrow\uparrow *}
\mathcal{M}_{42}^{\uparrow\uparrow *}
\right]
+
2\,\mathrm{Re}
\left[
\mathcal{M}_{22}^{\downarrow\downarrow}
\mathcal{M}_{43}^{\downarrow\downarrow}
\mathcal{M}_{23}^{\downarrow\downarrow *}
\mathcal{M}_{42}^{\downarrow\downarrow *}
\right],
\\
\mathcal{C}_{24}^{24}
&=
2\,\mathrm{Re}
\left[
\mathcal{M}_{22}^{\uparrow\uparrow}
\mathcal{M}_{44}^{\uparrow\uparrow}
\mathcal{M}_{24}^{\uparrow\uparrow *}
\mathcal{M}_{42}^{\uparrow\uparrow *}
\right]
+
2\,\mathrm{Re}
\left[
\mathcal{M}_{22}^{\downarrow\downarrow}
\mathcal{M}_{44}^{\downarrow\downarrow}
\mathcal{M}_{24}^{\downarrow\downarrow *}
\mathcal{M}_{42}^{\downarrow\downarrow *}
\right],
\\[2mm]
\mathcal{C}_{23}^{12}
&=
2\,\mathrm{Re}
\left[
\mathcal{M}_{21}^{\uparrow\uparrow}
\mathcal{M}_{32}^{\uparrow\uparrow}
\mathcal{M}_{22}^{\uparrow\uparrow *}
\mathcal{M}_{31}^{\uparrow\uparrow *}
\right]
+
2\,\mathrm{Re}
\left[
\mathcal{M}_{21}^{\downarrow\downarrow}
\mathcal{M}_{32}^{\downarrow\downarrow}
\mathcal{M}_{22}^{\downarrow\downarrow *}
\mathcal{M}_{31}^{\downarrow\downarrow *}
\right],
\\
\mathcal{C}_{23}^{13}
&=
2\,\mathrm{Re}
\left[
\mathcal{M}_{21}^{\uparrow\uparrow}
\mathcal{M}_{33}^{\uparrow\uparrow}
\mathcal{M}_{23}^{\uparrow\uparrow *}
\mathcal{M}_{31}^{\uparrow\uparrow *}
\right]
+
2\,\mathrm{Re}
\left[
\mathcal{M}_{21}^{\downarrow\downarrow}
\mathcal{M}_{33}^{\downarrow\downarrow}
\mathcal{M}_{23}^{\downarrow\downarrow *}
\mathcal{M}_{31}^{\downarrow\downarrow *}
\right],
\\
\mathcal{C}_{23}^{14}
&=
2\,\mathrm{Re}
\left[
\mathcal{M}_{21}^{\uparrow\uparrow}
\mathcal{M}_{34}^{\uparrow\uparrow}
\mathcal{M}_{24}^{\uparrow\uparrow *}
\mathcal{M}_{31}^{\uparrow\uparrow *}
\right]
+
2\,\mathrm{Re}
\left[
\mathcal{M}_{21}^{\downarrow\downarrow}
\mathcal{M}_{34}^{\downarrow\downarrow}
\mathcal{M}_{24}^{\downarrow\downarrow *}
\mathcal{M}_{31}^{\downarrow\downarrow *}
\right],
\\
\mathcal{C}_{23}^{23}
&=
2\,\mathrm{Re}
\left[
\mathcal{M}_{22}^{\uparrow\uparrow}
\mathcal{M}_{33}^{\uparrow\uparrow}
\mathcal{M}_{23}^{\uparrow\uparrow *}
\mathcal{M}_{32}^{\uparrow\uparrow *}
\right]
+
2\,\mathrm{Re}
\left[
\mathcal{M}_{22}^{\downarrow\downarrow}
\mathcal{M}_{33}^{\downarrow\downarrow}
\mathcal{M}_{23}^{\downarrow\downarrow *}
\mathcal{M}_{32}^{\downarrow\downarrow *}
\right],
\\
\mathcal{C}_{23}^{24}
&=
2\,\mathrm{Re}
\left[
\mathcal{M}_{22}^{\uparrow\uparrow}
\mathcal{M}_{34}^{\uparrow\uparrow}
\mathcal{M}_{24}^{\uparrow\uparrow *}
\mathcal{M}_{32}^{\uparrow\uparrow *}
\right]
+
2\,\mathrm{Re}
\left[
\mathcal{M}_{22}^{\downarrow\downarrow}
\mathcal{M}_{34}^{\downarrow\downarrow}
\mathcal{M}_{24}^{\downarrow\downarrow *}
\mathcal{M}_{32}^{\downarrow\downarrow *}
\right],
\\[2mm]
\mathcal{C}_{22}^{12}
&=
2\,\mathrm{Re}
\left[
\mathcal{M}_{21}^{\uparrow\uparrow}
\mathcal{M}_{22}^{\uparrow\uparrow}
\mathcal{M}_{21}^{\uparrow\uparrow *}
\mathcal{M}_{22}^{\uparrow\uparrow *}
\right]
+
2\,\mathrm{Re}
\left[
\mathcal{M}_{21}^{\downarrow\downarrow}
\mathcal{M}_{22}^{\downarrow\downarrow}
\mathcal{M}_{21}^{\downarrow\downarrow *}
\mathcal{M}_{22}^{\downarrow\downarrow *}
\right],
\\
\mathcal{C}_{22}^{13}
&=
2\,\mathrm{Re}
\left[
\mathcal{M}_{21}^{\uparrow\uparrow}
\mathcal{M}_{23}^{\uparrow\uparrow}
\mathcal{M}_{21}^{\uparrow\uparrow *}
\mathcal{M}_{23}^{\uparrow\uparrow *}
\right]
+
2\,\mathrm{Re}
\left[
\mathcal{M}_{21}^{\downarrow\downarrow}
\mathcal{M}_{23}^{\downarrow\downarrow}
\mathcal{M}_{21}^{\downarrow\downarrow *}
\mathcal{M}_{23}^{\downarrow\downarrow *}
\right],
\\
\mathcal{C}_{22}^{14}
&=
2\,\mathrm{Re}
\left[
\mathcal{M}_{21}^{\uparrow\uparrow}
\mathcal{M}_{24}^{\uparrow\uparrow}
\mathcal{M}_{21}^{\uparrow\uparrow *}
\mathcal{M}_{24}^{\uparrow\uparrow *}
\right]
+
2\,\mathrm{Re}
\left[
\mathcal{M}_{21}^{\downarrow\downarrow}
\mathcal{M}_{24}^{\downarrow\downarrow}
\mathcal{M}_{21}^{\downarrow\downarrow *}
\mathcal{M}_{24}^{\downarrow\downarrow *}
\right],
\\
\mathcal{C}_{22}^{23}
&=
2\,\mathrm{Re}
\left[
\mathcal{M}_{22}^{\uparrow\uparrow}
\mathcal{M}_{23}^{\uparrow\uparrow}
\mathcal{M}_{22}^{\uparrow\uparrow *}
\mathcal{M}_{23}^{\uparrow\uparrow *}
\right]
+
2\,\mathrm{Re}
\left[
\mathcal{M}_{22}^{\downarrow\downarrow}
\mathcal{M}_{23}^{\downarrow\downarrow}
\mathcal{M}_{22}^{\downarrow\downarrow *}
\mathcal{M}_{23}^{\downarrow\downarrow *}
\right],
\\
\mathcal{C}_{22}^{24}
&=
2\,\mathrm{Re}
\left[
\mathcal{M}_{22}^{\uparrow\uparrow}
\mathcal{M}_{24}^{\uparrow\uparrow}
\mathcal{M}_{22}^{\uparrow\uparrow *}
\mathcal{M}_{24}^{\uparrow\uparrow *}
\right]
+
2\,\mathrm{Re}
\left[
\mathcal{M}_{22}^{\downarrow\downarrow}
\mathcal{M}_{24}^{\downarrow\downarrow}
\mathcal{M}_{22}^{\downarrow\downarrow *}
\mathcal{M}_{24}^{\downarrow\downarrow *}
\right].
\end{aligned}
\label{eq:C_coefficients_PM_QSH}
\end{equation}

The important point is that the probe-induced modification of the QSH shot noise is therefore not associated with a new form of the voltage-probe correction, and the final expression for $S_{34}$ in the QSH case also follows the compact form as in Eq. (\ref{eq:EM_shot_compact}). Rather, the correction retains precisely the same structure as in the QH case, while the microscopic correlations entering each term contain the contributions of both helical spin channels. The first term in Eq.~\eqref{eq:final_S34_PM_QSH} describes the intrinsic QSH current correlation between terminals $3$ and $4$, whereas the remaining terms account for the feedback generated by the fluctuating voltage of terminal $2$. The same procedure can consequently be applied to the $\Delta_T$ noise, with each coherent spin-resolved noise coefficient replaced by its corresponding $\Delta_T$ contribution. This establishes a unified scattering-theory description of both QH and QSH systems in the presence of inelastic relaxation, with the distinction between the two systems entering through their respective spin-resolved scattering amplitudes and conductances rather than through the structure of the probe-induced noise correction.

\subsection{Analytical expression for $\Delta_T$ noise with VP}

We next obtain the closed-form expression for the temperature-driven cross correlation after incorporating the VP constraint. The \(\Delta_T\)-noise cross-correlation between terminals \(i\) and \(j\) as shown in Eq. (12) of Ref. \cite{mishra2026delta} is given by
\begin{equation}
\label{eq:DeltaT}
\begin{split}
\Delta_{T,0}^{ij}
={}&-2G_0\int dE\sum_{\gamma,\delta}
\bigl[f_\gamma(E)-f_a(E)\bigr]
\bigl[f_\delta(E)-f_b(E)\bigr]\left[
\mathcal{M}_{i\gamma}^{\dagger}(E)
\mathcal{M}_{i\delta}(E)
\mathcal{M}_{j\delta}^{\dagger}(E)
\mathcal{M}_{j\gamma}(E)
\right],
\qquad i\neq j,
\end{split}
\end{equation}
where \(G_0=2e^2/h\), and \(\mathcal{M}_{i\gamma}\) denotes the scattering amplitude from an incoming state in terminal \(\gamma\) to an outgoing state in terminal \(i\). Here, \(f_a(E)\) and \(f_b(E)\) are the auxiliary distribution functions introduced to ensure current conservation in the evaluation of the nonequilibrium noise cross-correlations.

For the present four-terminal QH setup, terminal \(1\) is maintained at the higher temperature, whereas terminals \(2\), \(3\), and \(4\) are kept at the common lower temperature. We therefore have \(f_2(E)=f_3(E)=f_4(E)\equiv f_c(E)\), where \(f_c(E)=1/[1+\exp(E/k_BT_c)]\) is the Fermi--Dirac distribution corresponding to the common temperature \(T_c\) of the cold terminals. We choose the auxiliary distributions as \(f_a(E)=f_b(E)=f_c(E)\). With this choice, the factors appearing in Eq.~\eqref{eq:DeltaT} become \(f_\gamma(E)-f_a(E)=f_1(E)-f_c(E)\) for \(\gamma=1\), and vanish for \(\gamma=2,3,4\). The same holds for the index \(\delta\). Consequently, all terms in the double sum vanish except the contribution with \(\gamma=\delta=1\). Equation~\eqref{eq:DeltaT} therefore reduces to
\begin{equation}
\begin{split}
\Delta_{T,0}^{ij}
={}&-2G_0\int_{-\infty}^{\infty}dE\,
\big[f_1(E)-f_c(E)\big]^2
\left[
\mathcal{M}_{i1}^{\dagger}
\mathcal{M}_{i1}
\mathcal{M}_{j1}^{\dagger}
\mathcal{M}_{j1}
\right].
\end{split}
\label{eq:DT_hot_terminal}
\end{equation}

The unitarity constraint now provides a useful simplification. For two distinct outgoing terminals \(i\) and \(j\), the orthogonality of the corresponding rows of the scattering matrix gives \(\sum_{\delta=1}^{4}\mathcal{M}_{i\delta}\mathcal{M}_{j\delta}^{\dagger}=0\). Multiplying this relation by \(\mathcal{M}_{i1}^{\dagger}\) from the left and \(\mathcal{M}_{j1}\) from the right, we obtain
$\mathcal{M}_{i1}^{\dagger}\mathcal{M}_{i1}
\mathcal{M}_{j1}^{\dagger}\mathcal{M}_{j1}
=
-\sum_{\delta=2}^{4}
\mathcal{M}_{i1}^{\dagger}\mathcal{M}_{i\delta}
\mathcal{M}_{j\delta}^{\dagger}\mathcal{M}_{j1}.$ Substituting this Equation into Eq.~\eqref{eq:DT_hot_terminal}, we find
\begin{equation}
\begin{split}
\Delta_{T,0}^{ij}
={}&2G_0\int_{-\infty}^{\infty}dE\,
\big[f_1(E)-f_c(E)\big]^2\sum_{\delta=2}^{4}
\mathcal{M}_{i1}^{\dagger}\mathcal{M}_{i\delta}
\mathcal{M}_{j\delta}^{\dagger}\mathcal{M}_{j1}.
\end{split}
\label{eq:DT_hot_cold_amplitudes}
\end{equation}

The sum over the cold terminals is real, as required for a current--current correlation. Introducing the scattering coefficients
\(\mathcal{C}_{ij}^{1\delta}
=2\,\mathrm{Re}\!\left[
\mathcal{M}_{i1}^{\dagger}\mathcal{M}_{i\delta}
\mathcal{M}_{j\delta}^{\dagger}\mathcal{M}_{j1}
\right]\), for \(\delta=2,3,4\), we can express the \(\Delta_T\)-noise cross-correlation as
\begin{equation}
\Delta_{T,0}^{ij}
=
G_0\sum_{\delta=2}^{4}
\mathcal{C}_{ij}^{1\delta}
\int_{-\infty}^{\infty}dE\,
\big[f_1(E)-f_\delta(E)\big]^2.
\label{eq:DT_pairwise_VP}
\end{equation}

In the last step, we have used $f_\delta(E)=f_c(E)$ for $\delta=2,3,4$. Thus, for the considered one-hot-terminal configuration, the $\Delta_T$-noise cross correlation is determined entirely by the correlations between the heated terminal $1$ and each of the three cold terminals. In particular, the contributions associated with the terminal pairs $(1,2)$, $(1,3)$, and $(1,4)$ enter the result, while pairs involving only cold terminals do not contribute.

For the temperature configuration considered in Eq.~\eqref{eq:DT_pairwise_VP}, the Fermi--Dirac distribution in terminal \(\gamma\) is \(f_\gamma(E)=1/[1+\exp(E/k_BT_\gamma)]\). Let \(f_0(E)\) denote the equilibrium occupation evaluated at the cold-reservoir temperature, given by \(f_0(E)=1/[1+\exp(E/k_BT)]\). For a small temperature variation \(\delta T_\gamma\) around this reference temperature, the distribution function can be expanded as
\begin{equation}
\label{eq:fermi_linear_T_VP}
f_\gamma(E)
\simeq
f_0(E,T)
+
\delta T_\gamma
\left.
\frac{\partial f_0(E,T)}{\partial T}
\right|_{T}.
\end{equation}
Here, the temperature derivative is
\(\partial f_0(E,T)/\partial T
= [E/(k_BT^2)]f_0(E,T)[1-f_0(E,T)]\).
Expanding the reservoir distributions to linear order in their temperature deviations gives
\(f_\gamma(E)-f_\delta(E)\simeq
(T_\gamma-T_\delta)[E/(k_BT^2)]f_0(E)[1-f_0(E)]\).

For the temperature configuration considered here, \(T_1-T_2=T_1-T_3=T_1-T_4=\Delta T\), whereas the temperature differences between the cold terminals vanish. Consequently, only pairs involving terminal \(1\) contribute to Eq.~\eqref{eq:DT_pairwise_VP}. The relevant energy integral, for \(\gamma=1\) and \(\delta=2,3,4\), is therefore
\begin{equation}
\label{eq:fermi_squared_T_VP}
\begin{split}
\int_{-\infty}^{\infty}dE\,
[f_1(E)-f_\delta(E)]^2
&\simeq
\frac{(\Delta T)^2}{k_B^2T^4}
\int_{-\infty}^{\infty}dE\,
E^2 f_0^2(E)[1-f_0(E)]^2=
\frac{\pi^2-6}{18}
\frac{k_B(\Delta T)^2}{T},
\qquad \delta=2,3,4.
\end{split}
\end{equation}
Hence, although the distribution-function difference is linear in \(\Delta T\), the leading partition-noise contribution is quadratic in the temperature bias.

It is convenient to introduce the thermal prefactor 
$\mathcal{F}_T
=
\frac{\pi^2-6}{18}\frac{k_B}{T}.$
Substituting Eq.~\eqref{eq:fermi_squared_T_VP} into Eq.~\eqref{eq:DT_pairwise_VP}, we obtain the intrinsic $\Delta_T$-noise cross correlation between terminals $3$ and $4$:
\begin{equation}
\label{eq:DT34_0_analytical_VP}
\begin{split}
\Delta_{T,0}^{34}
=
G_0\mathcal{F}_T(\Delta T)^2
\left[
\mathcal{C}_{34}^{12}
+\mathcal{C}_{34}^{13}
+\mathcal{C}_{34}^{14}
\right].
\end{split}
\end{equation}
This expression has the same reservoir-pair structure as the coherent shot-noise correlation, with the thermal prefactor $\mathcal{F}_T(\Delta T)^2$ replacing the voltage-dependent factor $eV$ and with only the pairs involving the heated terminal contributing.

Similarly, the intrinsic $\Delta_T$-noise correlations involving the
probe terminal $2$ are
\begin{equation}
\begin{split}
\label{eq:DT24_0_analytical_VP}
\Delta_{T,0}^{24}
&=
G_0\mathcal{F}_T(\Delta T)^2
\left[
\mathcal{C}_{24}^{12}
+
\mathcal{C}_{24}^{13}
+
\mathcal{C}_{24}^{14}
\right],\,\,\,
\Delta_{T,0}^{23}
=
G_0\mathcal{F}_T(\Delta T)^2
\left[
\mathcal{C}_{23}^{12}
+
\mathcal{C}_{23}^{13}
+
\mathcal{C}_{23}^{14}
\right],\,\,\,
\Delta_{T,0}^{22}
=
G_0\mathcal{F}_T(\Delta T)^2
\left[
\mathcal{C}_{22}^{12}
+
\mathcal{C}_{22}^{13}
+
\mathcal{C}_{22}^{14}
\right].
\end{split}
\end{equation}

The above quantities describe the intrinsic $\Delta_T$-noise
correlations calculated from the scattering region before incorporating
the fluctuating voltage-probe feedback. The voltage probe modifies these
correlations through the same self-consistent fluctuation mechanism
encountered for the quantum shot noise. The voltage-probe-induced
$\Delta_T$-noise cross correlation is therefore
\begin{equation}
\label{eq:probeVP_DT}
\begin{split}
\Delta_T^{34}
={}&
\Delta_{T,0}^{34}
-\frac{G_{32}}{G_{22}}\Delta_{T,0}^{24}
-\frac{G_{42}}{G_{22}}\Delta_{T,0}^{23}
+\frac{G_{32}G_{42}}{G_{22}^{2}}
\Delta_{T,0}^{22}.
\end{split}
\end{equation}

Substituting Eqs.~\eqref{eq:DT34_0_analytical_VP}--\eqref{eq:DT24_0_analytical_VP}
into Eq.~\eqref{eq:probeVP_DT}, gives the following closed expression,
\begin{equation}
\label{eq:final_DT34_VP}
\begin{split}
\Delta_T^{34}
={}&
G_0\mathcal{F}_T(\Delta T)^2
\Bigg\{
\mathcal{C}_{34}^{12}
+\mathcal{C}_{34}^{13}
+\mathcal{C}_{34}^{14}
-\frac{G_{32}}{G_{22}}
\left[
\mathcal{C}_{24}^{12}
+\mathcal{C}_{24}^{13}
+\mathcal{C}_{24}^{14}
\right]
-\frac{G_{42}}{G_{22}}
\left[
\mathcal{C}_{23}^{12}
+\mathcal{C}_{23}^{13}
+\mathcal{C}_{23}^{14}
\right]
+\frac{G_{32}G_{42}}{G_{22}^{2}}
\left[
\mathcal{C}_{22}^{12}
+\mathcal{C}_{22}^{13}
+\mathcal{C}_{22}^{14}
\right]
\Bigg\},
\end{split}
\end{equation}


with $\mathcal{F}_T = \frac{\pi^2 - 6}{18T}k_B$. We consider $\Delta T = 0.1 T$ in our work specifically in order to be within the linear-response regime. Reorganizing the result in terms of the reservoir-pair coefficients gives
\begin{equation}
\begin{split}
\Delta_T^{34}(\mathrm{QH;VP})
={}&G_0 k_BT\frac{\pi^2-6}{18}
\left(\frac{\Delta T}{T}\right)^2
\sum_{\delta=2}^{4}
\Bigg[
\mathcal C_{34}^{1\delta}
-\frac{G_{32}}{G_{22}}\mathcal C_{24}^{1\delta}
-\frac{G_{42}}{G_{22}}\mathcal C_{23}^{1\delta}
+\frac{G_{32}G_{42}}{G_{22}^{2}}
\mathcal C_{22}^{1\delta}
\Bigg].
\end{split}
\label{eq:DT_VP_grouped}
\end{equation}
Recognizing the expression in square brackets as the probe-induced reservoir-pair coefficient \(\widetilde{\mathcal C}_{34}^{1\delta}\), defined in Eq.~\eqref{eq:EM_Ctilde}, we obtain
\begin{equation}
\begin{split}
\Delta_T^{34}(\mathrm{QH;VP})
={}&G_0 k_BT\frac{\pi^2-6}{18}
\left(\frac{\Delta T}{T}\right)^2
\sum_{\delta=2}^{4}
\widetilde{\mathcal C}_{34}^{1\delta}.
\end{split}
\label{eq:DT_VP_compact_sum}
\end{equation}
Expanding the sum over the three reservoir pairs, the final compact expression becomes
\begin{equation}
\begin{split}
\Delta_T^{34}(\mathrm{QH;VP})
={}&G_0 k_BT\frac{\pi^2-6}{18}
\left(\frac{\Delta T}{T}\right)^2
\Big[
\widetilde{\mathcal C}_{34}^{12}
+\widetilde{\mathcal C}_{34}^{13}
+\widetilde{\mathcal C}_{34}^{14}
\Big],
\end{split}
\label{eq:DT_VP_compact}
\end{equation}

which is same as Eq. (\ref{eq:EM_DT_compact}a) of End Matter. For the quantum spin Hall (QSH) setup, the analytical expression for
the $\Delta_T$ noise retains the same form as that obtained for the
quantum Hall (QH) setup. Since the scattering is spin conserving, the
total noise correlation is obtained by summing the contributions from
the two independent spin channels. Thus,
$\Delta_T^{34}
=
\sum_{\sigma\in\{\uparrow,\downarrow\}}
\Delta_T^{34;\sigma\sigma}.$
Likewise, every intrinsic $\Delta_T$-noise correlation entering
Eq.~\eqref{eq:final_DT34_VP} is understood as the corresponding sum
over the two spin-conserving channels,
$\Delta_{T,0}^{ij}
=
\sum_{\sigma\in\{\uparrow,\downarrow\}}
\Delta_{T,0}^{ij;\sigma\sigma}.$
The conductances entering the voltage-probe correction are similarly
the total QSH conductances obtained by summing over the two spin
channels,
$G_{ij}
=
\sum_{\sigma\in\{\uparrow,\downarrow\}}
G_{ij}^{\sigma\sigma}.$
Consequently, the QSH result is obtained from
Eq.~\eqref{eq:final_DT34_VP} by using the corresponding total
spin-resolved intrinsic noise correlations and conductances.

\subsection{Analytical expression for $\Delta_T$ noise in the presence of a voltage-temperature probe in QH and QSH setup}

We now extend the $\Delta_T$ noise calculation to a probe whose electrochemical potential and temperature are both determined self-consistently, i.e., VTP. We
consider terminal $2$ as the VTP, while terminals $1$, $3$, and $4$
constitute the physical terminals. With all electrical biases set to zero, the reservoir temperatures are assigned as follows $V_1=V_2=V_3=V_4=0$, whereas the temperature configuration is
given by $T_1=T+\Delta T/2$, $T_3=T_4=T-\Delta T/2$, while the probe
temperature is written as $T_2=T+\delta T_2$.

The stationary VTP is fixed by the simultaneous requirement of zero charge and heat current. Since all voltages are zero, the charge-current
condition $\langle I_2\rangle=0$ immediately gives $V_2=0$. The
remaining probe condition is therefore the vanishing of the average
heat current, $\langle J_2\rangle=0$. In linear response, this condition
can be written as
\begin{equation}
\label{eq:heat_probe_condition_PM}
K_{21}\frac{\Delta T}{2}
+K_{22}\delta T_2
-K_{23}\frac{\Delta T}{2}
-K_{24}\frac{\Delta T}{2}
=0,
\end{equation}
where $K_{ij}$ denotes the thermal conductance relating the
heat current at terminal $i$ to the temperature variation at
terminal $j$. Solving Eq.~\eqref{eq:heat_probe_condition_PM} for
the probe temperature gives
$
\delta T_2
=
\frac{-K_{21}+K_{23}+K_{24}}{2K_{22}}\Delta T.$ For convenience, we introduce the dimensionless parameter $
\zeta_T
=
\frac{-K_{21}+K_{23}+K_{24}}{2K_{22}},$
such that $\delta T_2=\zeta_T\Delta T$. The corresponding temperature
differences are therefore
$T_1-T_2=(1/2-\zeta_T)\Delta T$,
$T_1-T_3=T_1-T_4=\Delta T$, and
$T_2-T_3=T_2-T_4=(1/2+\zeta_T)\Delta T$.

The intrinsic \(\Delta T\)-noise cross-correlations can be calculated directly using Eq.~\eqref{eq:DT_pairwise_VP}. To this end, we expand the Fermi--Dirac distributions to first order in the temperature difference, as given in Eq.~\eqref{eq:fermi_linear_T_VP}, and use the temperature configuration specified above. Accordingly, the coherent \(\Delta T\)-noise cross-correlation between terminals \(3\) and \(4\) in presence of a VTP takes the form
\begin{equation}
\label{eq:DT34_0_analytical}
\begin{split}
\Delta_{T,0}^{34}
={}&
G_0\mathcal{F}_T(\Delta T)^2
\Bigg[
\mathcal{C}_{34}^{12}
\left(\frac{1}{2}-\zeta_T\right)^2
+\mathcal{C}_{34}^{13}
+\mathcal{C}_{34}^{14}
+\left(\frac{1}{2}+\zeta_T\right)^2
\left(
\mathcal{C}_{34}^{23}
+\mathcal{C}_{34}^{24}
\right)
\Bigg].
\end{split}
\end{equation}

Similarly, the coherent $\Delta_T$-noise correlations involving
terminal $2$ are
\begin{equation}
\label{eq:DT24_0_analytical}
\begin{split}
\Delta_{T,0}^{24}
={}&
G_0\mathcal{F}_T(\Delta T)^2
\Bigg[
\mathcal{C}_{24}^{12}
\left(\frac{1}{2}-\zeta_T\right)^2
+\mathcal{C}_{24}^{13}
+\mathcal{C}_{24}^{14}
+\left(\frac{1}{2}+\zeta_T\right)^2
\left(
\mathcal{C}_{24}^{23}
+\mathcal{C}_{24}^{24}
\right)
\Bigg],\\
\Delta_{T,0}^{23}
={}&
G_0\mathcal{F}_T(\Delta T)^2
\Bigg[
\mathcal{C}_{23}^{12}
\left(\frac{1}{2}-\zeta_T\right)^2
+\mathcal{C}_{23}^{13}
+\mathcal{C}_{23}^{14}
+\left(\frac{1}{2}+\zeta_T\right)^2
\left(
\mathcal{C}_{23}^{23}
+\mathcal{C}_{23}^{24}
\right)
\Bigg],\\
\Delta_{T,0}^{22}
={}&
G_0\mathcal{F}_T(\Delta T)^2
\Bigg[
\mathcal{C}_{22}^{12}
\left(\frac{1}{2}-\zeta_T\right)^2
+\mathcal{C}_{22}^{13}
+\mathcal{C}_{22}^{14}
+\left(\frac{1}{2}+\zeta_T\right)^2
\left(
\mathcal{C}_{22}^{23}
+\mathcal{C}_{22}^{24}
\right)
\Bigg].
\end{split}
\end{equation}

The above expressions describe the coherent $\Delta_T$-noise
correlations, i.e., the noise correlations calculated from the
scattering region before incorporating the fluctuating VTP
feedback. The VTP modifies these correlations through the
same self-consistent fluctuation mechanism encountered for the quantum
shot noise. In particular, the VTP induced $\Delta_T$-noise
cross-correlation is obtained by replacing the intrinsic shot-noise
correlations in the probe relation by their corresponding intrinsic
$\Delta_T$-noise correlations:
\begin{equation}
\label{eq:probePM_DT1}
\begin{split}
\Delta_T^{34}
={}&
\Delta_{T,0}^{34}
-\frac{G_{32}}{G_{22}}\Delta_{T,0}^{24}
-\frac{G_{42}}{G_{22}}\Delta_{T,0}^{23}
+\frac{G_{32}G_{42}}{G_{22}^{2}}
\Delta_{T,0}^{22}.
\end{split}
\end{equation}

Substituting Eqs.~\eqref{eq:DT34_0_analytical}--\eqref{eq:DT24_0_analytical}
into Eq.~\eqref{eq:probePM_DT1}, the final expression for the
$\Delta_T$-noise cross correlation is
\begin{equation}
\label{eq:final_DT34_PM}
\begin{split}
\Delta_T^{34}
={}&
G_0\mathcal{F}_T(\Delta T)^2
\Bigg\{
\mathcal{C}_{34}^{12}
\left(\frac{1}{2}-\zeta_T\right)^2
+\mathcal{C}_{34}^{13}
+\mathcal{C}_{34}^{14}
+
\left(\frac{1}{2}+\zeta_T\right)^2
\left(
\mathcal{C}_{34}^{23}
+\mathcal{C}_{34}^{24}
\right)-
\frac{G_{32}}{G_{22}}
\Bigg[
\mathcal{C}_{24}^{12}
\left(\frac{1}{2}-\zeta_T\right)^2
+\mathcal{C}_{24}^{13}
+\mathcal{C}_{24}^{14}
\\
&\qquad\qquad+
\left(\frac{1}{2}+\zeta_T\right)^2
\left(
\mathcal{C}_{24}^{23}
+\mathcal{C}_{24}^{24}
\right)
\Bigg]
-
\frac{G_{42}}{G_{22}}
\Bigg[
\mathcal{C}_{23}^{12}
\left(\frac{1}{2}-\zeta_T\right)^2
+\mathcal{C}_{23}^{13}
+\mathcal{C}_{23}^{14}
+
\left(\frac{1}{2}+\zeta_T\right)^2
\left(
\mathcal{C}_{23}^{23}
+\mathcal{C}_{23}^{24}
\right)
\Bigg]
\\
&\qquad \qquad+
\frac{G_{32}G_{42}}{G_{22}^{2}}
\Bigg[
\mathcal{C}_{22}^{12}
\left(\frac{1}{2}-\zeta_T\right)^2
+\mathcal{C}_{22}^{13}
+\mathcal{C}_{22}^{14}
+
\left(\frac{1}{2}+\zeta_T\right)^2
\left(
\mathcal{C}_{22}^{23}
+\mathcal{C}_{22}^{24}
\right)
\Bigg]
\Bigg\},\,\,\, \mathrm{with}\,\,\,\mathcal{F}_T = \frac{\pi^2 - 6}{18T}k_B.
\end{split}
\end{equation}

For the voltage-temperature probe (VTP) case, we have already seen that the temperature response of the probe is characterized by the parameter
$\zeta_T$, which contains \(K_{ij}\), which are the thermal-conductance matrix elements. In the linear-response regime, for a scattering matrix, which is energy-independent, the Wiedemann--Franz law relates the thermal and electrical conductance coefficients as
$K_{ij}=L_0TG_{ij},
L_0=\frac{\pi^2 k_B^2}{3e^2},$
where \(L_0\) is the Lorenz number. Therefore, we obtain the expression of $\zeta_T$ to be, $
\zeta_T=
\frac{-G_{21}+G_{23}+G_{24}}{2G_{22}}.$
From current conservation
$G_{21}+G_{22}+G_{23}+G_{24}=0$. $\zeta_T$ can be further rewritten as $\zeta_T
=\frac{-G_{21}-G_{21}-G_{22}}{2G_{22}}
=-\frac{G_{21}}{G_{22}}-\frac12.$ Introducing \(\eta=-G_{21}/G_{22}\), we therefore arrive at $
\zeta_T=\eta-\frac12.$ It follows that
$\left(\frac12-\zeta_T\right)^2=(1-\eta)^2,
\left(\frac12+\zeta_T\right)^2=\eta^2.$

Using these relations, \(\Delta_T\)-noise cross correlation in Eq.~\eqref{eq:final_DT34_PM} in terms of \(\eta\) is 
\begin{equation}
\begin{split}
\Delta_T^{34}(\mathrm{QH;VTP})
={}&G_0 k_BT\frac{\pi^2-6}{18}
\left(\frac{\Delta T}{T}\right)^2
\Bigg\{
(1-\eta)^2\mathcal C_{34}^{12}
+\mathcal C_{34}^{13}
+\mathcal C_{34}^{14}+\eta^2
\left(\mathcal C_{34}^{23}
+\mathcal C_{34}^{24}\right)-\frac{G_{32}}{G_{22}}
\Big[
(1-\eta)^2\mathcal C_{24}^{12}
+\mathcal C_{24}^{13}
+\mathcal C_{24}^{14}\\&
+\eta^2\left(
\mathcal C_{24}^{23}
+\mathcal C_{24}^{24}\right)
\Big]-\frac{G_{42}}{G_{22}}
\Big[
(1-\eta)^2\mathcal C_{23}^{12}
+\mathcal C_{23}^{13}
+\mathcal C_{23}^{14}
+\eta^2\left(
\mathcal C_{23}^{23}
+\mathcal C_{23}^{24}\right)
\Big]+\frac{G_{32}G_{42}}{G_{22}^{2}}
\Big[
(1-\eta)^2\mathcal C_{22}^{12}
+\mathcal C_{22}^{13}
+\mathcal C_{22}^{14}\\
&
+\eta^2\left(
\mathcal C_{22}^{23}
+\mathcal C_{22}^{24}\right)
\Big]
\Bigg\}.
\end{split}
\label{eq:DT_VTP_eta_expanded}
\end{equation}

To obtain a compact representation, we collect the terms corresponding to each reservoir pair. Equation~\eqref{eq:DT_VTP_eta_expanded} can then be rearranged as
\begin{equation}
\begin{split}
\Delta_T^{34}(\mathrm{QH;VTP})
={}&G_0 k_BT\frac{\pi^2-6}{18}
\left(\frac{\Delta T}{T}\right)^2
\Bigg\{
(1-\eta)^2
\Bigg[
\mathcal C_{34}^{12}
-\frac{G_{32}}{G_{22}}\mathcal C_{24}^{12}
-\frac{G_{42}}{G_{22}}\mathcal C_{23}^{12}
+\frac{G_{32}G_{42}}{G_{22}^{2}}
\mathcal C_{22}^{12}
\Bigg]\\
&+\Bigg[
\mathcal C_{34}^{13}
-\frac{G_{32}}{G_{22}}\mathcal C_{24}^{13}
-\frac{G_{42}}{G_{22}}\mathcal C_{23}^{13}
+\frac{G_{32}G_{42}}{G_{22}^{2}}
\mathcal C_{22}^{13}
\Bigg]+\Bigg[
\mathcal C_{34}^{14}
-\frac{G_{32}}{G_{22}}\mathcal C_{24}^{14}
-\frac{G_{42}}{G_{22}}\mathcal C_{23}^{14}
+\frac{G_{32}G_{42}}{G_{22}^{2}}
\mathcal C_{22}^{14}
\Bigg]\\
&+\eta^2
\Bigg[
\mathcal C_{34}^{23}
-\frac{G_{32}}{G_{22}}\mathcal C_{24}^{23}
-\frac{G_{42}}{G_{22}}\mathcal C_{23}^{23}
+\frac{G_{32}G_{42}}{G_{22}^{2}}
\mathcal C_{22}^{23}
\Bigg]+\eta^2
\Bigg[
\mathcal C_{34}^{24}
-\frac{G_{32}}{G_{22}}\mathcal C_{24}^{24}
-\frac{G_{42}}{G_{22}}\mathcal C_{23}^{24}
+\frac{G_{32}G_{42}}{G_{22}^{2}}
\mathcal C_{22}^{24}
\Bigg]
\Bigg\}.
\end{split}
\label{eq:DT_VTP_grouped}
\end{equation}
Recognizing the expressions in square brackets as the probe-induced reservoir-pair coefficients \(\widetilde{\mathcal C}_{34}^{\gamma\delta}\), defined in Eq.~\eqref{eq:EM_Ctilde}, we finally obtain
\begin{equation}
\begin{split}
\Delta_T^{34}(\mathrm{QH;VTP})
={}&G_0 k_BT\frac{\pi^2-6}{18}
\left(\frac{\Delta T}{T}\right)^2
\Big[
(1-\eta)^2\widetilde{\mathcal C}_{34}^{12}
+\widetilde{\mathcal C}_{34}^{13}
+\widetilde{\mathcal C}_{34}^{14}
+\eta^2\left(
\widetilde{\mathcal C}_{34}^{23}
+\widetilde{\mathcal C}_{34}^{24}
\right)
\Big],
\end{split}
\label{eq:DT_VTP_compact}
\end{equation}

which is same as Eq. (\ref{eq:EM_DT_compact}b) of End Matter. We consider $\Delta T = 0.1 T$ in our work specifically in order to be within the linear-response theory. For the quantum spin Hall (QSH) setup, the analytical expression for the $\Delta_T$ noise retains exactly the same form as that obtained for the quantum Hall (QH) setup. The difference arises only from the spin degree of freedom: since the scattering is spin conserving, the total noise correlation is the sum of the contributions from the two independent spin channels. Thus, every intrinsic $\Delta_T$-noise correlation entering the expression is understood as the sum of its spin-up and spin-down components, $\Delta_T^{ij;0}=\Delta_T^{ij;\uparrow\uparrow;0}+\Delta_T^{ij;\downarrow\downarrow;0}$. Similarly, the thermal conductances entering the voltage-temperature probe condition are obtained by summing the corresponding spin-resolved thermal conductances, $K_{ij}=K_{ij}^{\uparrow\uparrow}+K_{ij}^{\downarrow\downarrow}$. Consequently, the probe-induced correction to the $\Delta_T$ noise has the same algebraic structure as in the QH case, with the spin-resolved intrinsic correlations and thermal conductances combined to give the total QSH response.

\end{document}